%% file: main.tex
\documentclass[10pt]{article} 

\usepackage[preprint]{tmlr}

\input{header}

\usepackage{url}

\title{Coalitional Rank Manipulation under Linear Social Influence: Complexity and Approximation}

\author{\name Shahrzad Haddadan \email shaddadan@business.rutgers.edu \\
      \addr Department of Management Science and Information Systems\\
      Rutgers Business School
      \AND
      \name Cheng Xin \email cxin@mail.fresnostate.edu \\
      \addr Department of Computer Science\\
      California State University, Fresno
      \AND
      \name Jie Gao \email jg1555@cs.rutgers.edu \\
      \addr Department of Computer Science\\
      Rutgers University}

\def\month{MM}  
\def\year{YYYY} 
\def\openreview{\url{https://openreview.net/forum?id=XXXX}} 

\begin{document}

\maketitle

\begin{abstract}
\input{Source/abstract}
\end{abstract}

\maketitle
\input{Source/intro}
\input{Source/contributions}

\input{Source/prelim}

\input{Source/results}

\input{Source/Algo}

\input{Source/new-exp}


\input{Source/conclusion}

\bibliography{main}
\bibliographystyle{tmlr}

\appendix
\newpage

\input{Source/appexp}

\input{Source/appalgogeneral}
\input{Source/calMtrxPsudo}
\newpage

\input{Source/appmatching}

\end{document}

%% file: header.tex
\usepackage{amsmath}
\usepackage{amsthm}
\usepackage{amsfonts}
\usepackage{amssymb}

\usepackage{makecell}
\usepackage{graphicx}
\usepackage{multirow}
\usepackage{hyperref}

\usepackage{algorithm}

\usepackage{algpseudocode}
\usepackage{thm-restate}
\makeatletter
\@ifundefined{newcounteralias}{}{%
  \renewcommand\thmt@autorefsetup{%
    \@xa\def\csname\thmt@envname autorefname\@xa\endcsname\@xa{\thmt@thmname}%
  }%
}
\makeatother
\usepackage{booktabs} 
\usepackage{subcaption}
\usepackage{xcolor}
\usepackage{tcolorbox}
\usepackage{tikz}
\usetikzlibrary{calc}
\usetikzlibrary{positioning}
\usepackage{wrapfig}
\usepackage{hyperref}
\usepackage{cleveref}
\usepackage{float}

\theoremstyle{plain}
\newtheorem{theorem}{Theorem}[section]
\newtheorem{lemma}[theorem]{Lemma}
\newtheorem{corollary}[theorem]{Corollary}
\theoremstyle{definition}
\newtheorem{definition}[theorem]{Definition}
\newtheorem{assumption}[theorem]{Assumption}
\theoremstyle{remark}
\newtheorem{remark}{Remark}
\newtheorem{example}{Example}
\newtheorem{problem}{Problem}

\newcommand{
\CalMatrx}{\textrm{CalMtrx}}
\newcommand{\AlgonameAggapp}{\AlgonameAgg$^{\approval}$}
\newcommand{\AlgonameCardapp}{\AlgonameCard$^{\approval}$}
\newcommand{\AlgonameAgg}{\textrm{CaggRIM}}
\newcommand{\AlgonameCard}{\textrm{CardRIM}}
\newcommand{\GreedyTot}{\textrm{GreedyAgg}}
\newcommand{\GreedyNoU}{\textrm{GreedyCard}}

\newcommand{\bij}{\mathrm{b}}

\newcommand{\fav}{\mathbf{c}}

\newcommand{\Rank}{{\rm{CardRI}}}
\newcommand{\OptAgg}{{\rm{OPTAgg}} }
\newcommand{\OptCard}{{\rm{OPTCard}}}

\newcommand{\Agg}{{\rm{AggRI}}}
\newcommand{\Rule}{\rm\bf{R}}

\newcommand{\U}{\mathcal{\mathcal U}}
\newcommand{\I}{\mathcal{I}}
\newcommand{\C}{\mathcal{C}}
\newcommand{\A}{\mathcal{A}}
\newcommand{\borda}{\mathrm{Borda}}
\newcommand{\approval}{\mathrm{apprv}}

\newcommand{\N}{\mathcal{N}}

\newcommand{\OPT}{\rm OPT}

%% file: Source/abstract.tex
Societal and economic decisions are often derived from users' preferences for a set of items. In today’s interconnected world, the social connections between users naturally influence the formation of these preferences. In this paper, we explore the problem of effectively promoting a specific product among a set of competing alternatives, using a group of predefined influencers who communicate item rankings across social ties.
We tackle several important algorithmic questions related to this problem.  First, 
we show that independent and sequential myopic strategies can be arbitrarily worse than coordinated optimization.
 Second, we demonstrate the computational hardness of several related problems, whether there is one influencer or multiple. Finally, under mild assumptions, we propose approximation algorithms for determining an approximately optimal strategy for a coalition of influencers.
Our results are supported by rigorous mathematical analysis, and validated by experiments on their practical applicability.



%% file: Source/intro.tex
\section{Introduction}
Aggregation of rankings representing people's preferences over a list of candidate items appears in a wide range of societal settings ranging from election to marketing. 
One crucial problem extensively studied in this domain is to understand how much the final outcome can be manipulated by a strategic player or a set of coordinated players, and the computational complexity of computing such strategies. 

In this paper we consider the problem of people's preference ranking being influenced in a social network. Social networks play a prominent role in information dissemination in modern life, and they have become a vital component in sales platforms, political campaigns, educational outlets, news channels, and more.  
In real-world applications such as viral marketing, various methods leverage social networks for the promotion of an item\citep{Leskovec2007-jz,Wilson2000-xk}.
Advertising on social networks has direct outcome (i.e, the subscribers or audience receiving the message make a purchase) as well as indirect outcome (people not receiving the direct message are motivated to buy or vote through word of mouth and the network effect). 
Seeding strategies (i.e., identifying the vertices on which advertisement or promotion is applied) that consider the indirect outcomes can be significantly more effective than alternatives \citep{Hinz2011-uk}. These strategies help campaign designers in maximizing the spread of a message within a network. However, in a competitive market where users are exposed to multiple campaigns, it is equally important for a product or service to stand out and be more appealing relative to its competitors.


Our work formalizes and investigates the problem of improving the rank of a target item relative to competing alternatives in settings where user rankings evolve across social ties. This framework applies to a variety of \emph{competitive viral marketing} scenarios in which influencers, rather than directly recommending target items to users, promote them indirectly by assigning them higher priority within their ranked campaign slates. 

\paragraph{Our Model and Problem} 
We consider a social network scenario with $m$ items on the market. Each agent has an innate score for each item which induces a (partial) ranking of these items and naturally the higher a product is ranked, the more likely the agent selects this item. The ranking of an agent is influenced by the ranking of its neighbors. 
We also assume that the seeds/influencers in an  advertising campaign have been identified, which is the widely studied problem of influence maximization for viral marketing~\citep{Kempe2003-he}. The advertisement at the influencers is in the form of a (partial) ranking of the products with the objective of promoting the ranking of a target product $\fav$ among other. 
Examples of such campaigns, in which target and competing items are presented in ranked lists, include the manipulation of voting systems, where manipulators not only cast votes directly but also exert social influence to alter the votes of other agents; news agencies, which, in an effort to remain impartial, cover a broad range of news stories while presenting them at different ranks and with varying degrees of emphasis; and e-commerce platforms, which promote a large set of products but may, at times, seek to increase the revenue generated by a specific brand.
 The goal is to investigate the computational complexity of finding effective strategies for influencers to best promote a target item. 

To model how the preferences/ranking of one agent influences others, we translate a ranked list to a scoring rule, where items that are more favored are given higher scores. The scores are shared/aggregated in a social network with widely used opinion dynamic models, e.g., \cite{DeGroot1974-ed} and \cite{Friedkin1990-wl}. Finally, these updated scores, sorted in a decreasing order, give a final (expressed) ranking at each agent. 

In the classical voting scenario, one common way to 
aggregate rankings is to use a scoring rule which derives a numerical value for each position in the ranked list, called positional voting. The higher a candidate is ranked the score is higher. The final ranking is simply the summation/average of the scores from all $n$ agents. Borda count \citep{BORDA,Emerson2013-ei}, with the $i$th position given a score value of $m-i$, is one of the most famous/widely used protocols. Multiwinner approval voting, or approval-based committee voting \citep{Aziz2017-vu, Aziz2014-qw} assigns a score $1$ to the approved items and $0$ to others. In this paper, we adopt a broadly applicable approach, defining a scoring rule as an assignment of non-increasing numerical values to rank positions. For example, these values could represent the click rate associated with a particular position in a recommender system.

When advertisements are in the form of a ranking of multiple competing items and especially with multiple influencers, how to coordinate the ranking of the influencers can be crucial. Obviously, all influencers will rank target item $\fav$ the highest. However, which items are ranked below $\fav$ can be tricky. For example, the product placed at the second place could be accidentally promoted as a `free-rider' which turns out to be a strong competitor and hurts the market share of the target item. 
It is well known in classical voting theory and computational social choice theory that competition for the top spots can critically depend on the ranking of alternatives further down in the list in positional voting. And there could be strategic responses in order to promote a certain candidate. 


Our problem is more complicated with the introduction of a network and the network effect, 
as the quantitative promotion from influencers on different agents can vary. Thus how an influencer ranks the alternative products can have non-trivial outcomes and different levels of impact on the market share overall. When there are multiple influencers, how they coordinate among themselves can also make a big difference. For example, two influencers can separately rank two strong competitors low in their rankings, which collectively maximizes the promotion of the target product. 

In social network studies, opinion formation and dynamics is one of the central topics and has been extensively studied \citep{Mossel2017-sd, Acemoglu2011-tx}. This topic focuses on the evolution of opinions on a single subject through the network influence.  
Our work extends the study of opinion dynamics to the setting of evaluations of multiple products and addresses the computational problems on how to promote a product and how to evaluate the campaign outcome.

Before formally presenting our setting and contributions, we summarize the related prior work.

\paragraph{Voting and Manipulation}\quad Due to Arrow's impossibility theorem, positional voting (and Borda count in particular) is subject to strategic behaviors from voters. A voter could misrepresent his/her choices in order to promote a candidate. As 
\cite{Gibbard1973-um} and 
\cite{Satterthwaite1975-tm} showed, every reasonable voting rule is manipulable. With a single manipulator, a simple greedy algorithm can find out whether a candidate can be made the winner with Borda count~\citep{Bartholdi1989-sx}. But certain other types of voting rules can be resistant to a single manipulator as computing the solution is NP-hard. On the other hand, except for very simple voting rules (such as plurality and the trivial one), computing whether the voting result can be altered to make a candidate the winner with a coalition of multiple manipulators with weights is NP-complete and approximation algorithms for deriving a coalitional manipulation strategy have been developed~\citep{Conitzer2007-jf,zuckerman2009algorithms,deshpande2024optimal}. Similar results exist for destructive setting (e.g., running a negative campaign to demote a candidate) and more elaborative manipulations can be found in the survey paper \citep{Rote2019-hjw}. Another related work studies  agents who engage in  social learning to infer a hidden underlying order of a set of given candidates \citep{Wine2026}. 

\paragraph{Network Manipulation and Opinion Dynamics}
A growing body of work explores how opinion dynamics models (e.g., DeGroot and Friedkin--Johnsen) can be strategically manipulated. \cite{dellarocas2006strategic} analyzes how firms strategically post fake online ratings to distort consumer perceptions, while \cite{mostagir2022when} models network susceptibility under strategic informational signaling. In electoral settings, several works examine how external actors alter election outcomes via structural graph modifications, such as adding or deleting edges or bribing voters \citep{brillIJCAI2016, bredereck2017manipulating, castiglioni2021election}. Similarly, \cite{wilder2018controlling} investigates influence maximization algorithms to shift voter candidate distributions in social networks. \cite{sahaVldb2025}  investigate seed selection—identifying $k$ target network nodes to maximize a campaign's winning likelihood under voting rules such as Borda or Copeland. 


\paragraph{Viral Marketing and Multiple Products}\quad In the literature on viral marketing, 
some works study generalizations of the Independent Cascade model and Threshold Models \citep{Kempe2003-he,granovetter1978threshold} with multiple competing or cooperative items \citep{lu2015competition,myers2012clash,liao2023popularity,zuo2022online,zarezade2017correlated}.  An agent’s state can transition from inactive to adopting any of the spreading items.
Some other prior works study how multiple campaigns augment each other through cross-sell \citep{Zhang2016-od, Narayanam2012-tt, Pathak2010-ic,Narayanam2014-dq, Zehmakan2023-fl}. One work studied fairness~\citep{Lu2013-rs} and considered seed selection to guarantee a similar cost-benefit ratio for multiple companies and products.
Others study competitive viral marketing from the perspective of one of the competing players by identifying the best strategy for the player \citep{Bharathi2007-mc}. 

Our framework differs from the above prior work  in two fundamental ways. First,  our model forces influencers to rank all items through a platform-specified scoring rule. Thus, optimizing the target item $\fav$ hinges on strategically ordering competitor candidates to control expressed score vectors across the network. Second, while classical voting manipulation often focuses on the  outcome of making a target candidate the election winner, our work optimizes objective functions that evaluate  rank improvement across all users, providing a fine-grained view of campaign impact. In short, our work formalizes how campaign organizers can optimize joint candidate permutations  to run a promotional campaign and best use the potential of viral marketing by explicitly
considering the ranking of alternative choices. Formally: 




%% file: Source/contributions.tex
\paragraph{Summary of our Contributions}

 Consider a set of competitive items  $\C$ and a set of networked agents $\A$ which comprises of a set of users $\U$ and a pre-fixed set of influencers $\I$.  Users assign an \emph{innate score} to all items inducing a (partial) ranking on $\C$. Influencers 
 \emph{partially rank} the items of $\C$  based on  \emph{scoring rules} which are specified by the platform, and exert social influence to manipulate the  \emph{expressed ranking} of items of other agents through network connections.
We model the problem of \emph{Rank Improvement in a Competitive Viral Market} as follows: given a favorite item $\fav\in \C$ and scoring rules $\Rule_1, \Rule_2,\dots, \Rule_k$ how should the influencers rank $\C$ to \emph{maximally} improve the \emph{expressed rank} of $\fav$ among all agents.  To this end, we consider two objective functions: \emph{aggregate rank improvement} and \emph{cardinality rank improvement}. Our results are summarized as follows: 

\begin{enumerate}
    \item We establish the hardness of finding an optimal solution for the two problems and we can show that \emph{aggregate rank improvement} has a polynomial time solution for any arbitrary scoring rule only if we have \emph{one influencer}. For the \emph{cardinality rank improvement} we show the NP-hardness for a  family of scoring rules  even when having only one influencer, see Table \ref{tab:hardness}. These results complement similar results in voting theory which show the hardness of manipulating a voting system \citep{Conitzer2007-jf}.

    \item We show that the specified exact myopic policies in which each  
influencer acts solely and irrevocably to maximize marginal improvement can produce an arbitrarily large error (Theorem \ref{app:lemma:coalition}), thus we concentrate on the scenario in which influencers are \emph{coordinated} and obtain a solution all together.  This contrasts with most viral marketing seeding algorithms, where constant approximation algorithms are achieved through the use of greedy strategy, in which influencers are selected sequentially, e.g.,  \cite{Kempe2003-he} seminal work. In addition, we evaluate our algorithms experimentally on synthetic, real-network, and no-network instances against myopic and coordinated heuristic baselines. 
    \item We consider the two variations of the problem of \emph{coalitional rank improvement} 
    , and we develop (approximation) algorithms for these cases. Table \ref{tab:algorithm} shows the runtime complexity and the approximation factor of these algorithms in  terms of parameters $n=\left|\U\right|$, $m=\left|\C\right|$ and $k=\left|\I\right|$. These results can be compared to approximation algorithms for manipulating voting systems 
 \citep{zuckerman2009algorithms,Rote2019-hjw}.    
\end{enumerate}
\input{Source/summary-side-byside-tables}


%% file: Source/summary-side-byside-tables.tex
\begin{table}[H]
\centering

\begin{subtable}[t]{0.48\textwidth}
\centering
\begin{tabular}{c|cc}
\toprule
 & $\left|\I\right|=1$  & $\left|\I\right|\geq 2$ \\
\midrule
\makecell[c]{\rotatebox{90}{$\Agg$}} & P (any rule) & NP-hard (Borda) \\
\makecell[c]{\rotatebox{90}{$\Rank$}} &  \multicolumn{2}{c}{
    \makecell[c]{
        NP-hard for  Borda \\
        and $W[2]$-hard for $\ell$-approval. 
    }
} \\

\bottomrule
\end{tabular}
\caption{\small Hardness of recommendation problems.}
\label{tab:hardness}
\end{subtable}%
\begin{subtable}[t]{0.43\textwidth} 
\centering
\begin{tabular}{c|cc} 
\toprule
 $\Agg$ & $\Rank$ \\
\midrule
$\Theta(mn^2 + m^2nk)$ & $\Theta(mn^2 + m^2nk)$ \\
\\
 $\Agg(\Sigma_{\I}) \geq \frac{\OPT}{k+1}$ & $\Rank(\Sigma_{\I}) \geq \frac{\OPT}{k+2}$ \\

\bottomrule
\end{tabular}
\caption{ \small Algorithms for coalitional rank improvement.}
\label{tab:algorithm}
\end{subtable}
\caption{Summary of our theoretical results.}
\label{tab:combined}
\end{table}

%% file: Source/prelim.tex
\section{Preliminaries}

Consider a set of items (candidates) $\C$ and networked agents $\A$ which comprises two non-intersecting sets: $n$ users $\U=\{u_1,u_2,\dots u_n\}$ and  $k$  influencers $\I=\{v_1,v_2,\dots,v_k\}$; thus, $\A=\U\cup \I$. Any agent including users and influencers assigns an \emph{innate score} to each item in $\C$ which corresponds to a (partial) ranking. These scores get updated to \emph{expressed scores} and \emph{expressed rankings} through network connections. We formalize this process as follows:  
 
 Considering an arbitrary indexing of the items $\C=\{c_1,c_2,\dots , c_m\}$, 
 any user $u\in \U$ assigns an innate score to any item $c_i\in \C$. This score present the utility that user $u$ expects to obtain from choosing $c_i$.  
We
let $\bij_u$
denote the vector of innate scores, thus, $\bij_u$ maps $\C$ to $(\mathbb{R}^+)^m$, where the $i$th entry  of the vector $\bij_u$ shows the innate  score of user $u$ for item $c_i$~. 


For any influencers $v\in \I$, $\bij_{v}$ is generated by  ranking the items in a specific order and then applying a \emph{scoring rule} $\Rule_v$, which converts the ranking into a vector of scores.

Formally, a scoring rule $\Rule$ is a  non-increasing and non-constant vector $\sigma^{\Rule}=\left(\sigma^{\Rule}(1), \sigma^{\Rule}(2), \dots, \sigma^{\Rule}(m)\right)\in \left(\mathbb{R}^+\right)^m$, i.e., 
for $i\in [m-1]$, $\sigma^{\Rule}(i)\geq \sigma^{\Rule}(i+1)$ and there is $j\in[m-1]$ such that $\sigma^{\Rule}(j)> \sigma^{\Rule}(j+1)$.
Some famous scoring rules used in voting theory are:  Borda count \citep{Mclean95} defined as $\sigma^{\borda}(i)=m-i$ for all $i \in [m]$, the $\ell$-approval score  (multiwinner approval voting, or approval-based committee voting), \citep{Aziz2017-vu, Aziz2014-qw} defined as $\sigma^{\approval}=1$ for $i\leq \ell$ for some $\ell<m$ and $0$ otherwise. Plurality and veto rules are special kind of approval rules with $\sigma^{\rm Plur}=(1,0,\dots , 0)$ and $\sigma^{\rm Veto}=(1,1,\dots , 1,0)$. The Borda score induces a total order over all $m$ candidates, while the $\ell$-approval score induces a partial order where $\ell$ incomparable elements are preferred over the remaining $m-\ell$ incomparable elements. 
We may also consider other interesting scoring rules, for instance, to describe top-$\ell$ rankings 
we may use $\sigma^{\mathrm{top}-\ell}$ with $\sigma^{\mathrm{top}-\ell}(i)=\ell+1-i$ for $i\leq \ell$ and $0$ otherwise.

Using the above terminology, any influencer $v$,  
selects a bijection   $r_v$ from $\C$ to $[m]$ which represents a ranking over $\C$.  
The vector $\bij_v$
 is then generated as follows: for any 
$c\in \C$,  the innate score of $v$ for item $c$ is defined as $\bij_{v}=
\left(\bij_v(c_1),\bij_v(c_2),\dots, \bij_v(c_m) \right)$, where $\bij_v(c_i)=\sigma^{\Rule_v}(r_v(c_i))$.

\smallskip 

\begin{example}
Consider    $\C=\{c_1,c_2,c_3,c_4\}$ and $\sigma^{\Rule}=\left(4,2,0,0\right)$. Influencer $v$ ranks the items of $\C$ as 
$r(c_1,c_2,c_3,c_4)=(2,3,1,4)$, using 
$\Rule$ this ranking generated the following scores: $\bij_v(c_1)=2, \bij_v(c_2)=0, \bij_v(c_3)=4, \bij_v(c_4)=0$.
\end{example}

The agents  are connected through a network. We denote the influence of any agent $s\in \U\cup \I$ on another agent $t\in \U\cup \I$ by $W_{st}$. We assume the influences are non-negative in general and that $W_{st}=0$ if $t\in \I$, i.e., the influencers are not influenced by other agents in the network.
The matrix $W$ naturally 
represents a weighted graph or the convergence form of widely used opinion dynamic models, e.g.,  \cite{DeGroot1974-ed} and 
\cite{Friedkin1990-wl}.
The users' innate scores will be updated by exchange of information with other agents in the network to \emph{expressed scores} as follows: 
\begin{equation}\label{eq:expressedbi}
\text{for any } u\in \U, c\in \C,\quad 
    \bij^{*}_{u}(c)=\sum_{s\in \A} W_{su}\bij_{s}(c)~.
\end{equation}

When considering the influence of a subset $S\subseteq \A$, the expressed score of $u\in \U$ w.r.t $S$ is defined:

\begin{equation}
  \bij^{*}_{u}(c\mid S)=\sum_{s\in S} W_{su}\bij_{s}(c)~.
\end{equation}
Thus, for all $u\in \U, c\in \C$,  $\bij_{u}^{*}(c)= \bij_{u}^{*}(c\mid \U)+\bij_{u}^{*}(c\mid \I)$. 

Based on the expressed scores, each user  will have an \emph{expressed  (partial) ranking} over the set of items. Formally, we define  \emph{the expressed ranking} of item $c\in \C$ for user $u$ w.r.t 
$S\subseteq \A$  as: 
\begin{equation}\label{eq:ex:rank}
    r^*_u(c\mid S)=\left|\{c'\mid \bij^*_u(c'\mid S)>  \bij^*_u(c\mid S)\}\right|+1~.
\end{equation}

Therefore,  the expressed ranking of $c$ for user $u$ is equal to  
$r^*_u(c)= r^*_u(c\mid \U\cup \I)$. 
Note that lower rank values correspond to a higher chance that user $u$ will choose the corresponding item, e.g., an item $c$ with  $r^*_u(c)=1$ is the most preferable item for $u$ and has the highest likelihood of being selected. 
We remark that unlike $\bij^*_u(c)$, it \emph{does not} hold that $r^*_u(c)=r^*_u(c\mid \I)+r^*_u(c\mid \U)$.

Influencers can strategically rank items to promote a specific product to users. Their influence depends not only on the strength of social ties but also on the underlying scoring rules, as demonstrated in \cref{exm:2}.

\begin{example}\label{exm:2}
Consider the following network with  users $\{u_1,u_2\}$ and influencers $\I=\{v\}$.

\smallskip 
\input{Source/exmpicture}

Consider $\C=\{c_1,c_2,c_3,c_4\}$ and the following  innate scores for the users:
 $\bij_{u_1}=(4,1,1,0)$, $\bij_{u_2}=(1,0,4,0)$, which will be updated to the expressed scores: 
$\bij^*_{u_1}(\C\mid \U)=(2.32,0.55,1.03,0)$, $\bij^*_{u_2}(\C\mid \U)=(1.27,0.20,2.08,0)$.

Assume that influencer $v$ is interested in promoting $c_3$, which is ranked second and below $c_1$ for $u_1$ (therefore, there is a gap of order $1.29$ in current expressed scores) and it is ranked first by $u_2$. If the scoring rule of $v$ is $\Rule=(4,0,0,0)$ then by placing $c_3$ at rank $1$ and putting the other items below it, $v$ is able to make $c_3$ exceed $c_1$ in $u_1$'s expressed ranking. However, if $\Rule=(4,3,2,1)$ there is no way for $v$ to change the ranking of $c_3$.
\end{example}

Using scoring rules  $\Rule_1, \Rule_2,\dots , \Rule_k$ (provided by the platform), the goal of the influencers is to  rank the items in $\C$ and exert their social influence in such a way to promote a preferred item $\fav\in \C$ among the users.

\subsection{Rank Improvement through Influencers' effect}\label{sec:probs}

Henceforth, using $\N$ we denote an arbitrary network consisting of  
 $k$ influencers $\I$, a set of $m$ items $\C$, and a set of $n$ users $\U$  with their innate scores $\{\bij_u\}_{u\in \U}$ as well as  an  influence matrix $W$. 

The influencers, having access to all parameters in $\N$, are tasked with promoting a designated item $\fav \in \C$ within the expressed rankings of users. Each influencer $v_i$ is assigned a scoring rule $\Rule_i$ by the platform. Our objective is to determine a set of $k$ rankings over $\C$,  so as to maximize the expressed rank of $\fav$ among the users.

We denote the set of all possible combinations of $k $ rankings of items in $\C$ by $\Sigma(\C,k)$, i.e., any $\Sigma\in \Sigma(\C,k)$ is a vector of $k$ bijection from $\C$ to $[m]$; where $m=\vert\C\vert$. We may  denote   $\Sigma=(r_1,r_2,\dots, r_k)$.  
In the rest of this section, we assume that a predefined  indexing of influencers and corresponding scoring  rules is given, i.e, $\I=\{v_1,v_2,\dots ,v_k\}$, and $\vec{\Rule}=\Rule_1,\Rule_2,\dots \Rule_k$ where $\Rule_i$ corresponds to $v_i$. When speaking of a $\Sigma=(r_1,r_2,\dots, r_k)\in\Sigma(\C,k)$, we assume that influencer $v_i$ uses bijection $r_i$ to (partially) rank $\C$.

\smallskip

Depending on how to evaluate the effectiveness of the promotion campaign, we formulate the optimization problem in two different ways:

\smallskip 

\begin{problem}[Aggregate Rank Improvement]\label{prob:agg} 
For any $\Sigma\in \Sigma(\C,k)$
the aggregate rank improvement of $\fav$ among $\U$ is: 
\[
\Agg\left(\fav,\Sigma\right)= \sum_{u\in \U} 
r^{*}_{u}(\fav\mid \U)-
r^{*}_{u}(\fav\mid \U\cup \I)
\]
The goal is to develop an algorithm which is able to identify 
\begin{equation}\label{eq:agg}
\OptAgg(\fav){=\ }\underset{\Sigma\in \Sigma(\C,k)}{\rm argmax\ } \Agg\left(\fav,\Sigma\right)~.
\end{equation}
\end{problem}

\begin{problem}[Cardinality  Rank Improvement]\label{prob:card} 
For any $\Sigma\in \Sigma(\C,k)$ we define 
the cardinality rank improvement to equal the total number of users in $\U$ for which the ranking of $\fav$ is strictly improved: 
\[
\Rank(\fav,\Sigma)= \sum_{u\in \U} \mathbf{1}\left(
r^{*}_{u}(\fav\mid \U)>
r^{*}_{u}(\fav\mid \U\cup \I)\right)
\]
The goal is to develop an algorithm which is able to identify 
\begin{equation}\label{eq:card}
\OptCard(\fav){=\ }\underset{\Sigma\in \Sigma(\C,k)}{\rm argmax\ } \Rank\left(\fav,\Sigma\right)~.
\end{equation}
\end{problem}

The technical core of this paper investigates the computational complexity and approximability of these two optimization problems. Crucially, the hardness of these problems depends on the underlying positional scoring rule. 

We define a \emph{generalized Plurality rule} as a scoring rule $\Rule$ satisfying $\sigma^{\Rule}(i) = \sigma^{\Rule}(j)$ for all $i, j \ge 2$. For instance, scoring vectors such as $(2,1,1,1,1)$ and $(3,0,0,0,0)$ both represent generalized Plurality rules. Under such rules, influencers maximize their impact simply by placing the target item $\fav$ in the top position, as the relative ordering of competing items has no effect. Consequently, both optimization problems are in $\mathrm{P}$ when restricted to generalized Plurality rules. In contrast, under general scoring rules, while influencers will naturally assign the top rank to $\fav$, the central algorithmic challenge lies in strategically coordinating the relative rankings of the remaining items.

%% file: Source/exmpicture.tex
{
  \centering
  \scalebox{0.9}{
    \begin{tikzpicture}[>=stealth, node distance=3cm, thick]

    \node[circle, draw, minimum size=12mm] (u1) {$u_1$};
    \node[circle, draw, minimum size=12mm, right of=u1] (u2) {$u_2$};

    \draw[->] (u2) edge[loop above] node {$1/6$} ();
    \draw[->] (u1) edge[loop above] node {$1/2$} ();


    \draw[<-, bend left=15] (u1) to node[above] {$1/2$} (u2);
    \draw[<-, bend left=15] (u2) to node[below] {$5/6$} (u1);


    \node[circle, draw, fill=orange!50, minimum size=12mm, right of=u2, xshift=0.5cm] (v1) {$v$};

    \draw[->, orange, thick] (v1) to[bend right=10] node[above right, black] {$1/2$} (u2);
    \draw[->, orange, thick] (v1) to[bend left=30] node[right, black] {$1/2$} (u1);

    \node[right=6cm of u2, yshift=0.2cm, align=center] (text) {
      The FJ model will converge to\\[2mm]
      $W^{\top}=
      \begin{pmatrix}
        0.55 & 0.12 & 0.33\\
        0.2  & 0.47 & 0.33\\
        0    & 0    & 1
      \end{pmatrix}$
    };
    \end{tikzpicture}
  }
}

%% file: Source/results.tex
\section{Computational Complexity of Problems for One vs Multiple Influencers}
\label{sec:results}

Our results show that the case of multiple influencers ($k>1$) can be substantially harder than a single-influencer scenario.

For \emph{Aggregate Rank Improvement}, we develop a polynomial-time algorithm when $k=1$, but show that when $k>1$ for a certain class of scoring rules, the problem becomes NP-hard. 

The reduction is to the following problem known as \emph{Permutation Sum}  known to be NP-Complete (see \cite{yu2004minimizing}). This reduction should remind the familiar reader of the work by \cite{davies2011complexity} which proves NP-hardness for changing the winner of a election using Borda count by unweighted election manipulators. 
\begin{problem}[Permutation Sum]\label{prob:permutation-sum} Given $n$ positive integers $x_1,x_2,\dots, x_n$ satisfying $\sum_{i=1}^n x_i=n(n+1)$, do there exist two permutations $\sigma$ and $\pi$ of $[n]$ such that $\forall i=1,2\dots,n,\ \sigma(i)+\pi(i)=x_i$? 
\end{problem}

We define the \emph{general Borda count} as a scoring rule  $\Rule$ satisfying:  there is a value $\Delta\in \mathbb{R}^+$ such that $\sigma^{\Rule}(i)=\Delta\cdot (m-i)$, for $i\in [m]$. 

\begin{theorem}\label{thm:hardness2}
If $\left|\I\right|\geq 2$ and influencers use  the general Borda count as scoring rules, 
    there is a polynomial time reduction from the Permutation Sum problem to Aggregate Rank Improvement. 
\end{theorem}

\begin{proof}
Assume having an instance of the Permutation Sum problem, thus, we have $x_1,x_2,\dots, x_n$ satisfying $\sum_{i=1}^n x_i=n(n+1)$.    
We construct the following instance of problem \ref{prob:agg} with two influencers as follows:

Let $\I=\{v_1, v_2\}$, both using scoring rule 
$\sigma^{\Rule}(i)=\Delta\cdot (m-i)$, for $i\in [m]$. Let 
$\C=\{c_1, c_2, \dots , c_n\}\cup \{\fav\}$, $\U=\{u\}$ who scores the products as $\bij^*_u(c_i\mid \U)=\Delta\cdot x_i$ and $\bij^*_u(\fav\mid \U)=0$. We let $W_{v_iu}=1$ for $i=1,2$~.
We now show that the aggregate rank improvement of $\fav$ is at least $n$ iff there is a solution to the permutation sum problem. 

Placing $\fav$ first in both rankings cannot worsen its expressed rank, so we may assume $r_1(\fav)=r_2(\fav)=1$. Then $\bij^*_u(\fav)=\Delta\cdot (2n)$.

Note that $\{r'_1(j)=r_1(j)-1\}_{j\in [n]}$ and 
$\{r'_2(j)=r_2(j)-1\}_{j\in [n]}$ form permutations of $[n]$. We now show that these permutation are the solution to Permutation Sum. 
Consider any other element $c_j$, we have: 
\[
\bij_u^*(c_j)=\Delta\cdot x_j+\Delta\cdot (2(n+1)-r_1(j)-r_2(j))=\Delta\cdot \left(x_j+2n- r'_1(j)-r'_2(j)\right)
\]
Therefore, $\fav$ is ranked no lower than $c_j$ iff:
\[
x_j+2n-r'_1(j)-r'_2(j)\leq 2n\iff x_j \leq r'_1(j)+r'_2(j)~.
\]

The aggregate rank improvement is $n$ iff $\fav$ has expressed rank $1$, allowing score ties.
Since $\sum_{i=1}^n x_i=n(n+1)$ we have that : $
\forall i, r'_1(i)+r'_2(i)\geq x_i $ iff $ \forall i, r'_1(i)+r'_2(i)= x_i$~. This completes the proof. 
\end{proof}

\smallskip

 We now show that for a family of scoring rules the problem of \emph{Cardinality Rank Improvement} is NP-hard. Even for one influencer. 
 




\begin{theorem}\label{thm:HardnessCard1}
Let $\mathcal MS$ be an instance of Max Set Cover with $m-1$ sets and budget $\ell$, where $1\le \ell\le m-1$. Given a  scoring rule $\Rule$  satisfying
\[
\sigma^{\Rule}(m-\ell)>\sigma^{\Rule}(m-\ell+1),
\]
there is a polynomial time reduction from $\mathcal{MS}$ to the  Cardinality Rank Improvement problem with one influencer using $\Rule$ such that its optimum equals the maximum number of elements that can be covered by at most $\ell$ sets in $\mathcal{MS}$.
\end{theorem}
\begin{proof}

Consider an instance of $\ell$ Max Set Cover. Let the universe be $U=\{u_1, u_2, \dots, u_n\}$ and the sets be $S=\{s_1,s_2, \dots, s_m\}$, where each $s_i\subseteq  U$ and the goal is to select $\ell$ sets to maximize total number of elements covered.

We  construct the following instance of Problem \ref{prob:card}.
We let the set of users $\U=U$, and the set $\{\fav,s_1,s_2,\dots, s_m\}$  present the candidate set to be ranked by $v$, thus, $\C=S\cup\{\fav\}$. 
Let $\mathtt{m}=m+1$ be $|\C|$. Let $v$ be an influencer with scoring rule $\Rule$ such that 
$  \sigma^{\Rule}(\mathtt{m}-\ell)\neq \sigma^{\Rule}(\mathtt{m}-\ell+1)$, and let $r$ be a ranking that is the solution to problem \ref{prob:card}. We define $\delta_1=\sigma^{\Rule}(1)-\sigma^{\Rule}(\mathtt{m}-\ell)$ and $\delta_2=\sigma^{\Rule}(1)-\sigma^{\Rule}(\mathtt{m}-\ell+1)$, and $\Delta=(\delta_1+\delta_2)/2$. Note that since $\sigma^{\Rule}(\mathtt{m}-\ell)> \sigma^{\Rule}(\mathtt{m}-\ell+1)$ we have: $\delta_2>\delta_1$ and $\Delta$ is the middle point of these two numbers. Therefore, any position $i\leq \mathtt{m}-\ell$ satisfies $\sigma^{\Rule}(1)-\sigma^{\Rule}(i)\leq \delta_1< \Delta$; we call these locations the ``top segment" of $r$. And 
 any position  $i\geq \mathtt{m}-\ell+1$ 
satisfies $\sigma^{\Rule}(1)-\sigma^{\Rule}(i)\geq \delta_2> \Delta$. We call these locations the ``bottom segment" of $r$.

Obviously, $v$ will put $\fav$ on the highest rank, and based on $\Delta$ we  divide the ranking $r$ to top and bottom segment as explained above. Note that the size of the bottom segment is $\ell$.
We now show how users in $\U$ assign scores to items  and what should be the network structure. We make the construction so that for any $u_i\in \U$ the rank of $\fav$ improves for $u_i$ after $v$ exerts influence iff there 
$ \exists s_j \text{ covering } u_i \text{ which is placed in the bottom segment of   } r
$.

Let us now describe the details of this construction:
Each user $u_i$ will assign the following scores to the items in $\C$:
$\forall u_i$, $\bij_{u_i}(\fav)=1$, $\bij_{u_i}(s_j)=\Delta+1$ if $s_j$ covers $u_i$ and $0$ otherwise.
There is no connection between the users in $\U$ except self-loops with weight $1$, and for any $u_i\in \U$ we have $W_{v,u_i}=1$. 
Note that before $v$ reveals their rankings the following is true:
If $s_j$ covers $u_i$ we have: 
$
 \bij^*_{u_i}(s_j\mid \U) - \bij^*_{u_i}(\fav\mid \U)  = \Delta 
$, 
and  if $s_j$ does not cover $u_i$ we have: 
$
 \bij^*_{u_i}(s_j\mid \U) < \bij^*_{u_i}(\fav\mid \U)  
$~.

Therefore, if  $s_j$ covers $u_i$, and $s_j$ is put in the bottom segment of $r$ we will have: $\bij^*_{u_i}(s_j) - \bij^*_{u_i}(\fav)\leq  \Delta -\delta_2<0 $ which implies $r^*_{u_i}(\fav)<r^*_{u_i}(s_j)$. 
Conversely, if  $s_j$ is \emph{not} put in the bottom segment of $\bij_v$ we will have:
$\bij^*_{u_i}(s_j) - \bij^*_{u_i}(\fav)\geq  \Delta -\delta_1>0 $~.

Summing up we have:
if $s_j$ covers $u_i$ we have $r^*_{u_i}(\fav)<r^*_{u_i}(s_j)$ iff $s_j$ is put at the bottom segment of $v$. Note that by construction only $s_j$s which cover $u_i$ are ranked higher than $\fav$ before the influencer's intervention. 
Thus placing $s_j$ in the bottom segment of $v$ moves the ranking of $
\fav$ before the ranking of $s_j$ for all users $u_i$ covered by sets corresponding to $s_j$.


Thus, a maximum coverage in the MaxSetCover instance will provide a maximum value of $\Rank$ for the influence problem and vice versa.
\end{proof}
\smallskip 
\begin{corollary}
From \Cref{thm:HardnessCard1} we can conclude that the \emph{Cardinality Rank Improvement} Problem is NP-hard when the scoring rule is Borda Count. For $\ell$-approval (regarding number of disapproved elements $m-\ell$ as a problem parameter), the problem  is $W[2]$- hard. However, for Veto or Plurality while they are subclasses of approval, we cannot infer NP-hardness from \cref{thm:HardnessCard1}. 
\end{corollary}

We complement the above hardness results with the following theorem which shows the existence of a polynomial time algorithm for \emph{Aggregate Rank Improvement} when $k=1$. The proof of this theorem will be presented after we introduce the algorithms in \Cref{sec:Algos}.

\smallskip 

\begin{restatable}{theorem}{oneinf}\label{thm:GeneralAgg1}
Let $\Rule$ be any scoring rule, and assume that we only have one influencer, i.e., $\I=\{v\}$. There is an algorithm which receives $\N$, $\Rule$ and $\fav$ as input, and it outputs $\OptAgg(\fav)$. The runtime of this algorithm is bounded by $O\left(mn^2+m^2n+m^{2.5}\log  (n+1)\right)$~.
\end{restatable}

The above results are summarized in \Cref{tab:hardness}. For the remaining cases, we develop approximation algorithms. The rest of this section provides a summary of their approximation guarantees and computational complexities.
These results are summarized in \cref{tab:algorithm}. All proofs  are deferred to \Cref{sec:Algos}, where we provide the full details of the algorithmic design and their corresponding analyses.

\subsection{Multiple Influencers}\label{sec:multiple}

Assume we have $k$ influencers, $\I=\{v_1,v_2,\dots, v_k\}$.
A common technique in the development of \emph{Influence Maximization} algorithms is to leverage the \emph{sub-modularity} of the objective functions with respect to the set of influencers and solve the problem using a  greedy strategy  by repeatedly by selecting the best strategy at each iteration for an influencer.  Unfortunately, neither of our objective functions are submodular with respect to the set of influencers. In fact we can show that the exact myopic policies specified below, in which each  
influencer $v_i$ solely and irrevocably maximizes the immediate marginal improvement can produce arbitrary large error for a family of scoring rules. 
\begin{restatable}{theorem}{thmcoalition}\label{app:lemma:coalition}
    Consider any common nonnegative, nonincreasing scoring rule $\Rule$ with $\sigma^{\Rule}(m-1)>\sigma^{\Rule}(m)$. Let $k>1$, $m\geq k+2$ and $n\gg k$. There exists a nonnegative linear-influence instance such that every profile $\Sigma$ produced by independent exact maximizers of the initial-state objective, or sequential exact maximizers of the marginal change in the global objective relative to the original baseline, satisfies
\[
\frac{\Agg(\fav,\OptAgg(\fav))}{\Agg(\fav,\Sigma)}=\Omega(n/k),\qquad
\frac{\Rank(\fav,\OptCard(\fav))}{\Rank(\fav,\Sigma)}=\Omega(n/k).
\]
\end{restatable}

\begin{proof}
The construction and proof are given in Appendix \ref{app:missingproofs}.
\end{proof}

The theorem motivates coordinated rankings by exhibiting worst-case limitations of the specified irreversible myopic policies. Our proposed approximation algorithms for Problems \ref{prob:agg} and \ref{prob:card} are \AlgonameAgg\ and \AlgonameCard, respectively. We assume that forming such a coalition is feasible for the influencers. The performance guarantees of these algorithms are stated in the following theorems.

\begin{theorem}\label{thm:GeneralAggk}
Consider a set of $k$ influencers with any scoring rule. Algorithm \AlgonameAgg\ receives the parameters of $\N$, $\Rule_1,\Rule_2,\dots, \Rule_k$ and $\fav$ as input, and it outputs $\Sigma\in \Sigma(\C,k)$, such that:
\[
\left(\frac{1}{k+1}\right)\Agg\left(\fav,\OptAgg(\fav)\right)\leq \Agg(\fav,\Sigma)~.
\]
The runtime of this algorithm is bounded by $\Theta\left(mn^2+m^2nk \right)$~.
\end{theorem}

\begin{theorem}\label{thm:GeneralCardk}
Consider a set of $k$ influencers with any scoring rule. Algorithm \AlgonameCard\ receives the parameters $\N$, $\Rule_1, \Rule_2,\dots \Rule_k$ and $\fav$ as input, and it outputs $\Sigma\in \Sigma(\C,k)$, such that:
\[
\left(\frac{1}{k+2}\right)\Rank\left(\fav, \OptCard(\fav)\right)\leq \Rank(\fav,\Sigma)
\]
The runtime of this algorithm is bounded by $\Theta\left(mn^2+m^2nk \right)$~.
\end{theorem}


Theorem \ref{thm:hardness2} demonstrates the hardness of Problem \ref{prob:agg}, even when the number of influencers is constant, but it applies only to generalized Borda scoring rules. This raises the question of whether using simpler scoring rules could make the rank improvement problems easier. This observation motivates future analysis of approval scoring rules.

%% file: Source/Algo.tex
\section{Algorithms for Coalitional Rank Improvement}
\label{sec:Algos}

We now present     \AlgonameAgg: \rm{Coalitional AGGregate Rank Improvement},  and \AlgonameCard: \rm{CARDinality Rank Improvement for Multiple influencers} which are \emph{approximation} algorithms for any general scoring rule and any number of influencers. Furthermore, we discuss how we can obtain an \emph{optimal solution} for Aggregate Rank Improvement when the number of influencers is only one (\cref{thm:GeneralAgg1}).
After introducing these algorithms and showing their theoretical guarantees, we introduce
an additional algorithm,  \AlgonameAgg++ for \emph{aggregate rank improvement} which exploits properties observed in the solution of previous algorithms. 


All of our algorithms, first construct a residual matrix $M$ by calling procedure  \CalMatrx.
This procedure does not use the influencers' information nor their scoring rules. 
The output of \CalMatrx\ is  an $ n\times (m-1)$  matrix $M$; where $n=\left|\U \right|$ and $m=\left|\C \right|$. We use $\bar{\C}$ to denote $\C\setminus \{\fav\}$. Let $u_1, u_2, \dots u_n$ and $c_1, c_2,\dots c_{m-1}$ be respectively an indexing of $\U$ and $\bar{\C}$. Matrix $M$  is defined: 
\begin{equation}\label{eq:resmtrx}
 M[i,j]=
 \bij^{*}_{u_i}(c_j\mid \U)- \bij^{*}_{u_i}(\fav\mid \U)~. \end{equation}
In other words, for any $u_i\in \U$ and $c_j\in \bar{\C}$, $M[i,j]$ denotes  the minimum amount that the expressed score of $
\fav$ needs to be increased compared to $c_j$ for $u_i$, so that $u_i$ ranks $c_j$  lower than $\fav$. If 
$M[i,j]<0$, it means that $\fav$ has a higher rank than $c_j$ in $u_i$'s expressed score even prior to receiving the influencers' effect. While
$M[i,j]\geq 0$ means that $c_j$ is either in tie with $\fav$ or ranked higher than it. 
Note that using \cref{eq:ex:rank} the rank of $\fav$ will change in $u_i$'s expressed ranking iff there is $c_j\in \bar{\C}$ which is ranked higher than $\fav$ in $r^*_{u_i}(\cdot \mid \U)$ and it stands in tie or lower than $\fav$  in $r^*_{u_i}(\cdot \mid \U\cup \I)$. 
Throughout the text, for $c=c_j$ and $u=u_i$ we may use $M[u,c]$, $M[u,j]$ or $M[i,c]$ to refer to $M[i,j]$. 
A pseudocode of \CalMatrx\ is presented in the appendix; see \Cref{alg:calmtrx}, and its runtime is $\Theta(mn^2)$.

\input{Source/alg-two-side-by-side}


Assume that all the parameters of the network $\N$ as well as a set of influencers  $\I=\{v_1,v_2,\dots, v_k\}$ and their scoring rules $\Rule_1,\Rule_2,\dots, \Rule_k$ are given. \AlgonameAgg\ and \AlgonameCard\ are both greedy algorithms which construct a solution $\Sigma_\I=\{r_{v_1},r_{v_2},\dots, r_{v_k}\}$.
In adapting this solution, a coalition of all the $k$ influencers must act in coordination and identify the solution by incorporating all  $\{W_{v u}\}_{v\in \I,u\in \U}$.


\paragraph{\textbf{Overview of  \AlgonameAgg\ and \AlgonameCard} } 
 Pseudocodes for  \AlgonameAgg\  and \AlgonameCard\ are  presented in \cref{alg:agg-general}, and \cref{alg:card-general}.
The algorithms are similar and their difference is in the selection of the greedy choice which we explain here. 
In both algorithms, we first call the procedure $\CalMatrx$ to find the residual matrix. 
Then we assign $\fav$ to the highest score possible in all influencers' rankings. 
Therefore, it remains to match for all influencers $v_\kappa$, $\kappa=1,2,\dots k$, any   $c\in \bar{\C}$ to a position $2,3,\dots , m$.
This assignment is performed by iterating over positions from bottom to top; taking $j=m$ down to $2$, and finding the best choice for $c$ for occupying position $j$ in all influencers' rankings (the for loop in \cref{alg:agg-general}). 
In each iteration $c$ is chosen in a greedy manner, to maximize the \emph{marginal gain} obtained by this assignment (\cref{alg:agg:greedy} and \cref{alg:greedy:card}). 
When a product $c$ is selected as the greedy choice, it will be assigned to position $j$ in all $r_{v_i}$, $v_i\in \I$, and it will be removed from the possible options for the next iterations.

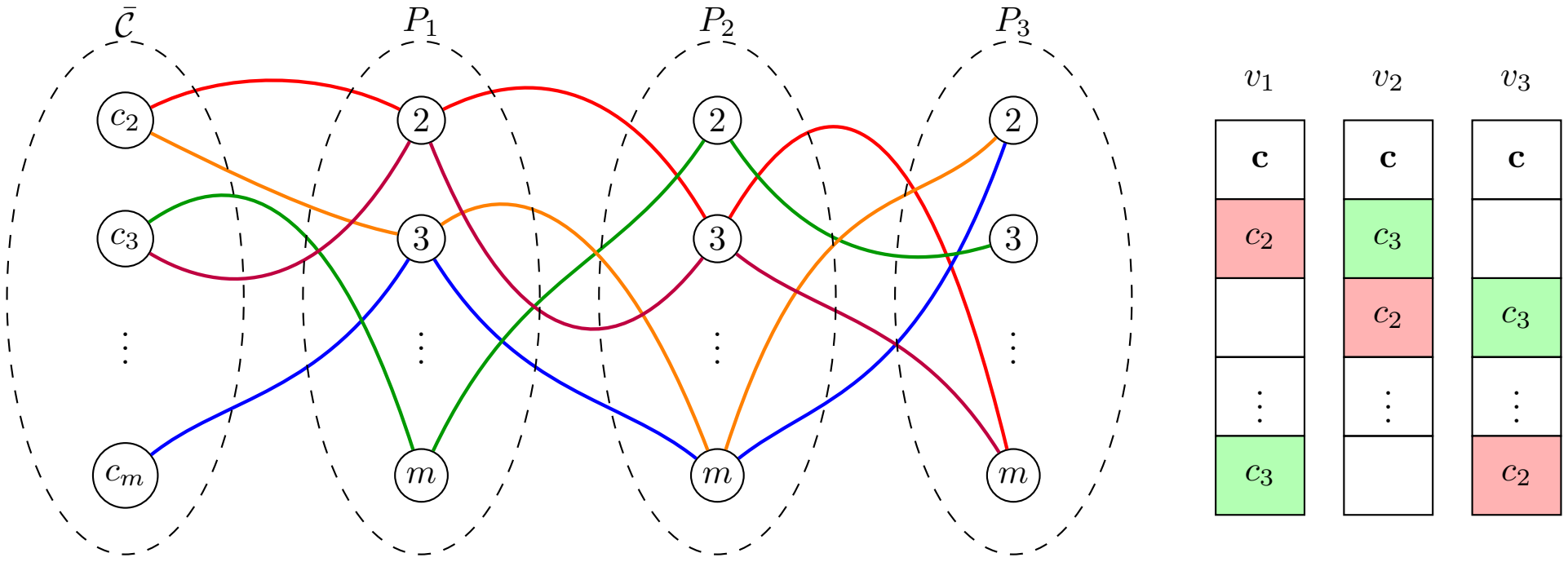
\begin{figure}
    \centering
 \input{Source/matchingpic}
    \caption{Correspondence of maximum matching in a hypergraph to rank improvement problems. The above shows a case where we have three influencers thus, the corresponding hypergraph is a complete 4 partite graph. Each hyper-edge represents an assignment of an item to positions among influencers. For instance, the red hyper-edge represents $r_1(c_2)=2$, $r_2(c_2)=3$ and $r_3(c_2)=m$ (colored by red), and the green hyper-edge represents $r_1(c_3)=m$, $r_2(c_3)=2$ and $r_3(c_3)=3$ (colored by green).   }
    \label{fig:matching}
\end{figure}

The main difference between the two algorithms is the calculation of the greedy choice at each iteration which originates from the different objective functions in Problems \ref{prob:agg} and \ref{prob:card}, and it leads to different approximation factors in \cref{thm:GeneralAggk,thm:GeneralCardk}. In particular, in Aggregate Rank Improvement  the objective function is \emph{additive}, thus, the gain obtained in all the iterations will be summed up and constitute the final gain. However, in Cardinality Rank Improvement the objective function is \emph{submodular}. In fact, this problem is similar to the set cover problem where in each iteration a subset of users will be covered. Note that here, additivity and sub-modularity is with respect to the set of products that have been assigned so far not the set of influencers. 

\paragraph{\textbf{Correspondence with maximum matching}} The correctness and the approximation factor obtained for both algorithms is based on a correspondence we develop between the two problems and finding a \emph{maximum matching in a hypergraph} (with additive or submodular weights).  The hypergraph we obtain has exponential number of hyperedges.
To avoid the exponential running time that would result from examining all of them, 
both algorithm exploit a  \emph{monotonicity property} of the gain function (See lemma \ref{lemm:mono}).  Leveraging the monotonicity property leads to the bottom to top assignment procedure.

We now present a construction that transforms each instance of our two problems to a weighted hypergraph and obtaining a maximum matching in it which is key in the proofs of \Cref{thm:GeneralAggk} and \Cref{thm:GeneralCardk}. \Cref{fig:matching} demonstrates this construction.

For any  network $\N$ with  the given parameters and scoring rules $\vec{\Rule}:\Rule_1, \Rule_2,\dots, \Rule_k$, we construct a $k+1$ partite, uniform hypergraph $\mathcal G$ as follows: the $k+1$ parts constituting the vertex set are: $\bar{\C}, P_1, P_2, \dots,   P_k$, where for any $\kappa \in [k]$  $P_\kappa$  consists of $m-1$ vertices, and these vertices represent empty positions $2,3,\dots m$ in the ranking of influencer $v_\kappa$. We denote each edge in this graph as $(c, \vec{j})$, where $c\in \bar{\C}$ and $\vec{j}=(j_1,j_2, \dots, j_k)\in \{2,3,\dots ,m\}^k$, which represents the assignment of product $c\in \bar{\C}$ to positions $j_1, j_2, \dots j_k$ respectively in the rankings of $v_1, v_2, \dots, v_k$. We define the weights of hyperedges differently in two problems based on the following definition:

Assume  that $c$ is assigned to position $j_1, j_2, \dots j_k$ by influencers $v_1,v_2, \dots, v_k$. Denoting $\vec{j}=(j_1,j_2,\dots , j_k)$. 
For any $c\in \bar{\C}$, we let  $\U_c(\vec{j})\subseteq \U$ be the set of users who rank $c$ higher than  $\fav$ before the influencers' intervention and will rank it lower than $\fav$ or in tie with $\fav$ after it. We have $u\in \U_{c}(\vec{j})$  iff: 
 \begin{equation}\label{eq:turnedusers}
 M[u,c]>0 \text{ and }
       \sum_{\kappa=1}^k  (\sigma^{\Rule_\kappa}(1)-\sigma^{\Rule_\kappa}(j_\kappa))\cdot W_{v_{\kappa} u}\geq  M[u,c]~. 
 \end{equation}

 For any $c\in \bar{\C}$, let $\vec{j}_c$ denote the positions of product $c$ in ranking of influencers. We have:
 \[
 r^*_u(\fav\mid \U )-r^*_u(\fav\mid \U\cup \I)=\sum_{c\in \bar{\C}}\mathbf{1}\left(u\in\U_{c}(\vec{j}_c)\right)~.
 \]
For Aggregate Rank Improvement, the weight of each hyper-edge 
is defined as the positive real number $w(e)=\left|\U_c(\vec{j})\right|\in \mathbb{R}^+$.
For Cardinality Rank Improvement, the weight of each hyper-edge $e= (c, \vec{j})$ is instead defined as the set $w(e)=\U_c(\vec{j})\subseteq \U$.

\input{Source/GreedyTot}
\input{Source/GreedyNou}

The following lemmas hold for the above construction: 
\begin{lemma}\label{lemm:corr}
Any optimal solution for Aggregate Rank Improvement which places the target item  $\fav$ first in all influencers rankings corresponds to a maximum-weight perfect matching in $\mathcal G$, with additive weights, and vice versa. Any optimal solution in Cardinality Rank Improvement which places the target item  $\fav$ first in all influencers rankings corresponds to a submodular maximum-weight perfect matching in $\mathcal G$ and vice versa. 
\end{lemma}
\begin{proof}
Let $\Sigma_\I$ denote an assignment in which  influencers  assign $\fav$ to the top rank and each $c\in \bar{\mathcal C}$ to positions $\vec{j}_c$. The Aggregate Rank Improvement of such assignment can be written as: 
    \begin{equation}\label{eq:Aggfunc}
\Agg\left(\fav,\Sigma_\I,\N\right)=\sum_{c\in \bar{\C}} \left| \U_c (\vec{j}_c)\right|~. 
\end{equation}
Therefore, a maximum matching in $\mathcal G$ is a bijection of $\bar{\C}$ to positions $2,3,\dots ,m$ which maximizes $\Agg\left(\fav,\Sigma_\I,\N\right)$ and vice versa. 

For Cardinality Rank Improvement  we have
\begin{equation}\label{eq:Cardfunc}   \Rank\left(\fav,\Sigma_\I,\N\right)=\left|\bigcup_{c\in \bar{\C}} \U_{c}(\vec{j}_c)\right|~.
\end{equation}

Thus, a submodular maximum matching in $\mathcal G$ is a bijection of $\bar{\C}$ to positions $2,3,\dots m$ which maximizes $\Rank\left(\fav,\Sigma_\I,\N\right)$ and vice versa. 
\end{proof}
\begin{lemma}\label{lemm:mono}
    For any arbitrary  $c\in \bar{\C}$, let $\vec{j}=(j_1, j_2, \dots, j_k)$ and $\vec{j'}=(j'_1,j'_2,\dots, j'_k)$ be any two arbitrary vectors satisfying $\forall \kappa \in [k], \ j_\kappa\leq j'_\kappa$, we have: $\U_c(\vec{j})\subseteq \U_c(\vec{j'})$~. 
\end{lemma}
\begin{proof}
    Follows immediately from the fact that for any $i\leq j\in [m]$, $\sigma^{\Rule}(i)\geq \sigma^{\Rule}(j)$ for any scoring rule $\Rule$, and the definition of $\U_c$.
\end{proof}

We are now ready to present the proof of correctness and runtime complexity of \AlgonameAgg\ and \AlgonameCard:
\paragraph{\textbf{Proof of \Cref{thm:GeneralAggk}.}}
    From Lemma \ref{lemm:corr} we conclude that by finding any (approximate) solution to a maximum matching in $\mathcal G$, we are able to find a corresponding solution for Aggregate Rank Improvement.
    Note that if the number of influencers is $k$, $\mathcal G$ will have $k+1$ parts. We can employ a greedy algorithm which selected a hyper-edge with highest weight at any iteration and removes all of its end points from search space until a matching is found. 
    It is known that such algorithm will produce a solution with  $1/(k+1)$ approximation factor (See \cref{thm:mathcing:additive}). 

    Note that $\mathcal G$ has $m^{k+1}$ edges. Thus,  in order to find an edge with maximum weight in polynomial time, we employ Lemma \ref{lemm:mono} as follows: For any $c\in \bar{\C}$ the edge $(c,m,m,\dots,m)$ has the maximum weight among all hyper-edges passing through it. Therefore, to find the hyper-edge with maximum weight it is enough to iterate over all $c\in \bar{\C}$ and find which product should be assigned to the  position $m$. We repeat this process until all items $c\in \bar{\C}$ 
    are assigned to $(m-1,m-1,\dots, m-1)$ down to $(2,2,\dots, 2)$. This motivates the bottom up assignments in the for loop in \Cref{alg:agg-general}~. 
    The runtime of the algorithm is the runtime of \CalMatrx\ plus  the runtime of the for loop. The for loop calls {\textsc{GreedyAgg}}, $m$ times and the run time of  {\textsc{GreedyAgg}}  is $\Theta( k m n)$; See \cref{alg:agg:greedy}.

\smallskip

\paragraph{\textbf{Proof of \Cref{thm:GeneralCardk}.}}
    The proof of this theorem is similar to the previous one with the difference that this time, we employ a greedy algorithm for submodular maximum matching thus, we have to remove the user that has been covered in \cref{alg:greedy:card} and employ \cref{thm:mathcing:submodular} for obtaining the approximation factor.

\medskip

\begin{remark}[The case of one influencer]

Finding a maximum matching in a graph can be solved in polynomial time (e.g., by the Hungarian algorithm or the more efficient algorithm of~\cite{Duan2012-ua}).
This problem however is NP-hard for $3$  dimensional hypergraphs.
When having only one influencer, by solving a maximum matching problem in a standard graph, we  find an optimal solution for Problem \ref{prob:agg}.
\end{remark}

\paragraph{\AlgonameAgg++}

The solutions output by both \AlgonameAgg\ and \AlgonameCard\ have the following property: 
\emph{All influencers will rank the items using a unique ranking. } This property is not a restriction imposed by the problem but a side effect of the monotonicity property and the greedy choice. Motivated by this observation, we devise \AlgonameAgg++ which finds the best solution in the feasible space of \AlgonameAgg{} by finding a maximum matching on a 2-dimensional graph, which can be solved \emph{exactly} in polynomial time. 

In particular, let $\mathcal G$ be the following weighted two partite 2-dimensional graph: the vertex set is constituted of two parts: $\bar{{\mathcal C}}, P$, and $P$ consists of $m-1$ vertices which represent positions $2,3,\dots, m$ for a unique ranking which all influencers will adopt. We denote each edge in this graph by $(c,j)$; where $j\in \{2,3,\dots m\}$ which present the assignment of product $c$ to position $j$. The weight of $(c,j)$ is the gain we get from this assignment therefore, it is defined as:
\[
w(c,j)
=
\sum_{u\in {\mathcal U}}
\mathbf 1\left[
M[u,c]>0
\ \text{and}\ 
\sum_{\kappa=1}^{k}
\left(
\sigma^{\Rule_\kappa} (1)- \sigma^{\Rule_\kappa} (j)\right)\cdot W_{v_\kappa u}\geq M[u,c]
\right].
\]

The following remark shows the runtime and approximation guarantee of \AlgonameAgg++ which is a straightforward application of \Cref{thm:GeneralAggk}, the fact that \AlgonameAgg++{} optimizes the same objective function of \AlgonameAgg{} only in its set of feasible solutions, and using the runtime of finding a maximum matching in 2-dimensional graphs. 

\begin{remark}
    The runtime of \AlgonameAgg++ is bounded by $
O \left(
mn^2+mnk+m^2n+m^{2.5}\log(n+1)
\right)$. Let the solution of  \AlgonameAgg{}  be $\Sigma$ and the  solution of  \AlgonameAgg++ be $\Sigma+$. We have that:
    \[
\left(\frac{1}{k+1}\right)\Agg\left(\fav,\OptAgg(\fav)\right)\leq \Agg(\fav,\Sigma)\leq \Agg(\fav,\Sigma+)~.
\]
\end{remark}

%% file: Source/alg-two-side-by-side.tex
\begin{figure}[h]
\centering

\begin{minipage}[t]{0.46\linewidth}
\begin{algorithm}[H]
   \caption{\AlgonameAgg} 
   \label{alg:agg-general}
\begin{algorithmic}
   \State {\bfseries Input:} $\mathcal{C}, \fav, \mathcal{U}, \mathcal{I}, W, \vec{\mathbf{R}} = \mathbf{R}_1, \mathbf{R}_2, \dots, \mathbf{R}_k$
   \State $M = \text{\textsc{CalMtrx}}(\mathcal{U}, W, \mathcal{C})$
   \State $m=|\mathcal{C}|$
   \State ${\mathcal{C}} = \mathcal{C} \setminus \{\fav\}$
  
       \State $\forall \kappa \ \mathbf{r}_{v_\kappa}(\fav) = 1$

   \For{$j = m$ downto $2$}
       \State $c_{\max} = \text{GreedyAgg}(\mathcal{U}, W, M, \vec{\mathbf{R}}, \mathcal{C}, j)$
             \State $\forall \kappa\ \mathbf{r}_{v_\kappa}(c_{\max}) = j$
       \State $\mathcal{C} = \mathcal{C} \setminus \{c_{\max}\}$
   \EndFor
   \State \textbf{Return} $\{\mathbf{r}_{v_\kappa}\}_{\kappa=1}^k$
\end{algorithmic}
\end{algorithm}
\end{minipage}
\hfill
\begin{minipage}[t]{0.51\linewidth}
\begin{algorithm}[H]
   \caption{\AlgonameCard}
   \label{alg:card-general}
\begin{algorithmic}
   \State {\bfseries Input:} $\mathcal{C}, \fav, \mathcal{U}, \mathcal{I}, W, \vec{\mathbf{R}} = \mathbf{R}_1, \mathbf{R}_2, \dots, \mathbf{R}_k$
   \State $M = \text{\textsc{CalMtrx}}(\mathcal{U}, W, \mathcal{C})$
     \State $m=|\mathcal{C}|$
     \State ${\mathcal{C}} = \mathcal{C} \setminus \{\fav\}$
 
         \State $\forall \kappa\ \mathbf{r}_{v_\kappa}(\fav) = 1$

   \For{$j = m$ downto $2$}
         \State $c_{\max}, U_{\text{cov}} = \text{GreedyCard}(\mathcal{U}, W, M, \vec{\mathbf{R}}, \mathcal{C}, j)$
             \State $\forall \kappa \ \mathbf{r}_{v_\kappa}(c_{\max}) = j$
       \State ${\mathcal{C} }= \mathcal{C} \setminus \{c_{\max}\}$
       \State $\mathcal{U} = \mathcal{U} \setminus U_{\text{cov}}$
   \EndFor
   \State \textbf{Return} $\{\mathbf{r}_{v_\kappa}\}_{\kappa=1}^k$
\end{algorithmic}
\end{algorithm}
\end{minipage}

\end{figure}

%% file: Source/matchingpic.tex
\begin{tikzpicture}[scale=0.8, transform shape]

\def\xsep{3}
\def\ysep{1.2}

\tikzstyle{vtx}=[circle, draw, inner sep=2pt]

\node[vtx] (c2) at (0,0) {$c_2$};
\node[vtx] (c3) at (0,-1.2) {$c_3$};
\node at (0,-2.2) {$\vdots$};
\node[vtx] (cm) at (0,-3.6) {$c_m$};

\node[vtx] (v12) at (3,0) {$2$};
\node[vtx] (v13) at (3,-1.2) {$3$};
\node at (3,-2.2) {$\vdots$};
\node[vtx] (v1m) at (3,-3.6) {$m$};

\node[vtx] (v22) at (6,0) {$2$};
\node[vtx] (v23) at (6,-1.2) {$3$};
\node at (6,-2.2) {$\vdots$};
\node[vtx] (v2m) at (6,-3.6) {$m$};

\node[vtx] (v32) at (9,0) {$2$};
\node[vtx] (v33) at (9,-1.2) {$3$};
\node at (9,-2.2) {$\vdots$};
\node[vtx] (v3m) at (9,-3.6) {$m$};

\draw[thick, red] (c2) .. controls (1,0.5) and (2,0.5) .. (v12)
                  .. controls (4,0.5) and (5,0.5) .. (v23)
                  .. controls (7,0.5) and (8,0.5) .. (v3m);

\draw[thick, blue] (cm) .. controls (1,-2.8) and (2,-2.8) .. (v13)
                   .. controls (4,-2.8) and (5,-2.8) .. (v2m)
                   .. controls (7,-2.8) and (8,-2.8) .. (v32);

\draw[thick, green!60!black] (c3) .. controls (1,-0.5) and (2,-0.5) .. (v1m)
                             .. controls (4,-1.5) and (5,-1.5) .. (v22)
                             .. controls (7,-1.5) and (8,-1.5) .. (v33);

\draw[thick, orange] (c2) .. controls (1,-0.5) and (2,-1) .. (v13)
                     .. controls (4,-0.5) and (5,-1) .. (v2m)
                     .. controls (7,-0.5) and (8,-1) .. (v32);

\draw[thick, purple] (c3) .. controls (1,-1.8) and (2,-1.8) .. (v12)
                     .. controls (4,-2.5) and (5,-2.5) .. (v23)
                     .. controls (7,-2) and (8,-2) .. (v3m);

\draw[dashed] (0,-1.8) ellipse (1.2cm and 2.6cm);
\draw[dashed] (3,-1.8) ellipse (1.2cm and 2.6cm);
\draw[dashed] (6,-1.8) ellipse (1.2cm and 2.6cm);
\draw[dashed] (9,-1.8) ellipse (1.2cm and 2.6cm);

\node at (0,1.0) {$\bar{\mathcal C}$};
\node at (3,1.0) {$P_1$};
\node at (6,1.0) {$P_2$};
\node at (9,1.0) {$P_3$};


\def\cellW{0.45} 

\def\xone{11.5}
\node at (\xone, 0.4) {$v_1$};
\draw (\xone-\cellW, 0) rectangle (\xone+\cellW, -0.8); 
\node at (\xone, -0.4) {$\fav$}; 
\draw[fill=red!30] (\xone-\cellW, -0.8) rectangle (\xone+\cellW, -1.6); 
\node at (\xone, -1.2) {$c_2$}; 
\draw (\xone-\cellW, -1.6) rectangle (\xone+\cellW, -2.4); 
\draw (\xone-\cellW, -2.4) rectangle (\xone+\cellW, -3.2); 
\node at (\xone, -2.8) {$\vdots$}; 
\draw[fill=green!30] (\xone-\cellW, -3.2) rectangle (\xone+\cellW, -4.0); 
\node at (\xone, -3.6) {$c_3$}; 

\def\xtwo{12.8}
\node at (\xtwo, 0.4) {$v_2$};
\draw (\xtwo-\cellW, 0) rectangle (\xtwo+\cellW, -0.8); 
\node at (\xtwo, -0.4) {$\fav$}; 
\draw[fill=green!30] (\xtwo-\cellW, -0.8) rectangle (\xtwo+\cellW, -1.6); 
\node at (\xtwo, -1.2) {$c_3$}; 
\draw[fill=red!30] (\xtwo-\cellW, -1.6) rectangle (\xtwo+\cellW, -2.4); 
\node at (\xtwo, -2.0) {$c_2$}; 
\draw (\xtwo-\cellW, -2.4) rectangle (\xtwo+\cellW, -3.2); 
\node at (\xtwo, -2.8) {$\vdots$}; 
\draw (\xtwo-\cellW, -3.2) rectangle (\xtwo+\cellW, -4.0); 

\def\xthree{14.1}
\node at (\xthree, 0.4) {$v_3$};
\draw (\xthree-\cellW, 0) rectangle (\xthree+\cellW, -0.8); 
\node at (\xthree, -0.4) {$\fav$}; 
\draw (\xthree-\cellW, -0.8) rectangle (\xthree+\cellW, -1.6); 
\draw[fill=green!30] (\xthree-\cellW, -1.6) rectangle (\xthree+\cellW, -2.4); 
\node at (\xthree, -2.0) {$c_3$}; 
\draw (\xthree-\cellW, -2.4) rectangle (\xthree+\cellW, -3.2); 
\node at (\xthree, -2.8) {$\vdots$}; 
\draw[fill=red!30] (\xthree-\cellW, -3.2) rectangle (\xthree+\cellW, -4.0); 
\node at (\xthree, -3.6) {$c_2$}; 

\end{tikzpicture}

%% file: Source/GreedyTot.tex
\begin{algorithm}[h]
   \caption{\GreedyTot}
   \label{alg:agg:greedy}
\begin{algorithmic}
   \State{\bfseries Input:} $\U,W,M,\vec{\Rule},\C,j$

   \State \textcolor{blue}{// this procedure evaluates the gain of assigning $\{c_i\}_{i=1}^{m-1}$ to position $j$ for all influencers and chooses the  highest gain.}
   \State $w=-1$
   \For{$c_i\in \C$}
   \State $\U_i=\emptyset$ 
   \textcolor{blue}{ // $\U_i=  \left\{
   u\in \U\mid M[u,i]>0 \ \& \sum_{\kappa=1}^k (\sigma^{\Rule_{\kappa}}(1)-\sigma^{\Rule_{\kappa}}(j))\cdot W_{v_\kappa u}\geq  M[u,i]
   \right\}$ (see \Cref{eq:turnedusers})}
   \For{$u\in \U$}
   \If{$M[u,i]>0$ \textbf{ and } $\sum_{\kappa=1}^k (\sigma^{\Rule_\kappa}(1){-}\sigma^{\Rule_\kappa}(j))W_{v_\kappa u}\geq  M[u,i]
   $}
   \State $\U_i=\U_i\cup \{u\}$
   \EndIf
   \EndFor
   \If{$\left|\U_i\right|>w$} \textcolor{blue}{ //  $\left|\U_i\right|$ is the gain of assigning $c_i$ to position $j$}
   \State $w=\left|\U_i\right|$, $c_{\max}=c_i$
   \EndIf
   \EndFor

 \State  {\bfseries Return} $c_{\max}$ 
\end{algorithmic}
\end{algorithm}

%% file: Source/GreedyNou.tex
\begin{algorithm}[h]
   \caption{\GreedyNoU}
   \label{alg:greedy:card}
\begin{algorithmic}
   \State {\bfseries Input:} $\U,W,M,\vec{\Rule},\C,j$

   \State {\color{blue}// this procedure evaluates the gain of assigning $\{c_i\}_{i=1}^{m-1}$ to position $j$ for all influencers' rankings and choose the one with highest gain.}
   \State $w=-1$
   \For{$c_i\in \C$}
    \State $\U_i=\emptyset$ 
   \textcolor{blue}{ // $\U_i=  \left\{
   u\in \U\mid M[u,i]>0\  \& \sum_{\kappa=1}^k (\sigma^{\Rule_{\kappa}}(1)-\sigma^{\Rule_{\kappa}}(j))\cdot W_{v_\kappa u}\geq  M[u,i]
   \right\}$ (see \Cref{eq:turnedusers})}
   \For{$u\in \U$}
   \If{ $M[u,i]>0$  \textbf{and} $\sum_{\kappa=1}^k (\sigma^{\Rule_{\kappa}}(1){-}\sigma^{\Rule_{\kappa}}(j))W_{v_\kappa u}\geq  M[u,i]
   $}
   \State $\U_i=\U_i\cup \{u\}$
   \EndIf
   \EndFor

   \If{$\left|\U_i\right|>w$}    {\color{blue} //  $\U_i\subseteq \U$ shows the set of users covered by assigning $c_i$ to position $j$}
   \State $w=\left|\U_i\right|$
   \State $c_{\max}=c_i$, $U_{\rm cov}=\U_i$
   \EndIf
   \EndFor

 \State  {\bfseries Return} $c_{\max}$ , $U_{\rm cov}$
\end{algorithmic}
\end{algorithm}

%% file: Source/new-exp.tex
\section{Experiments}\label{sec:experiment}

\Cref{app:lemma:coalition} establishes a worst-case limitation of irreversible exact myopic policies. We complement this analysis with an empirical evaluation on 22-item Borda instances across three regimes: fully synthetic score profiles (\cref{exp:synthetic}), semi-synthetic profiles on nine real social networks (\cref{exp:semi}), and broader preference profiles evaluated both on the nine networks and without a user network (\cref{exp:additional-preferences}). Throughout, ranks use the strictly-greater convention in \cref{eq:ex:rank}; exact formulas, full nine-network tables, additional figures, and running times are deferred to the appendix \cref{asec:exp_details}.

\paragraph{Common setup and metrics.}
Every experiment uses $k=|\I|=10$ influencers, $m=|\C|=22$ items consisting of target $\fav$ and competing items $\bar{\C}=\{c_1,\ldots,c_{21}\}$ (with popular item $c_1$ when present), and Borda scores with single-influencer span $\Delta=\sigma^{\Rule}(1)-\sigma^{\Rule}(m)=21$ (varied to $\ell_p$ scoring rules in \cref{app:lp-curvature}). We report normalized AggRI and CardRI ratios relative to the maximum possible pre-intervention improvement if $\fav$ reached first place for every user, along with per-input win/tie/loss counts and the \emph{mean margin} in percentage points (pp) against the best baseline on each input. In the network and no-network sweeps (\cref{exp:semi,exp:additional-preferences}), influencer-to-user weights $W_{vu}$ are drawn independently from $\mathrm{Uniform}[0,2\mu]$ across $17$ values $\mu\in\{0.20,0.25,\ldots,1.00\}$ (five fixed seeds per $\mu$). With a user network, innate Borda scores evolve to a user-only Friedkin--Johnsen (FJ) equilibrium (equal weight $\tfrac12$ on innate scores and neighborhood average), are uniformly rescaled by a single calibration multiplier, and then receive additive influencer contributions once without further network propagation; without a user network---a bipartite influencer-to-user setting with no user--user ties---expressed scores equal the calibrated innate scores directly (exact protocol in \cref{app:experiment_protocol}).

\paragraph{Baselines.}
We compare \AlgonameAgg, \AlgonameAgg++, and \AlgonameCard\ against three baseline classes (implementation and tie-breaking details in \cref{app:sec:det}):

Every method places the target $\fav$ in position $1$ for all $k=10$ influencers and orders the remaining $m-1=21$ competing items $\bar{\C}=\{c_1,\ldots,c_{21}\}$ as follows:
\begin{enumerate}
\item \emph{Random}: independently samples a uniform random permutation of $\bar{\C}$ for each influencer.
\item \emph{Independent-greedy}: for each influencer $v_\kappa$ separately, runs the single-influencer ($k=1$) greedy \AlgonameAgg\ (for AggRI) or \AlgonameCard\ (for CardRI) routine against the pre-intervention user scores $\bij^*_u(\cdot\mid\U)$, treating all other influencers as contributing zero.
\item \emph{Sequential-greedy}: processes influencers in fixed order $v_1,\ldots,v_k$, applying the same $k=1$ greedy routine to $v_\kappa$ on the accumulated score profile $\bij^*_u(\cdot\mid\U\cup\{v_1,\ldots,v_{\kappa-1}\})$ (with updated residual matrix $M^{(\kappa)}[u,c]=\bij^*_u(c\mid\U\cup\{v_1,\ldots,v_{\kappa-1}\})-\bij^*_u(\fav\mid\U\cup\{v_1,\ldots,v_{\kappa-1}\})$) while omitting future influencers $v_{\kappa+1},\ldots,v_k$. For CardRI, the $k=1$ greedy routine is a heuristic rather than an exact best response, and its sequential calls do not certify exact global marginal maximization relative to $\bij^*_u(\cdot\mid\U)$.
\item \emph{Independent-exact} (AggRI only): for each influencer $v_\kappa$ separately, constructs the bipartite matching edge weights $w_\kappa(c,j)=\sum_{u\in\U}\mathbf{1}\bigl[M[u,c]>0\text{ and }(\sigma^{\Rule}(1)-\sigma^{\Rule}(j))W_{v_\kappa u}\ge M[u,c]\bigr]$ on the initial profile and solves for an exact maximum-weight bipartite matching (\cref{thm:GeneralAgg1}).
\item \emph{Sequential-exact} (AggRI only): processes influencers in fixed order $v_1,\ldots,v_k$; at step $\kappa$, solves an exact maximum-weight bipartite matching for $v_\kappa$ whose edge weight $w_\kappa(c,j)$ equals the marginal number of user--item pairs $(u,c)$ with $M[u,c]>0$ that cross from strictly above $\fav$ to at or below $\fav$ upon adding $v_\kappa$'s contribution, measured relative to the initial profile $\bij^*_u(\cdot\mid\U)$ given the already fixed rankings of $v_1,\ldots,v_{\kappa-1}$.
\item \emph{RivalLast} (informed coalitional heuristic): places $\fav$ first and a designated rival last for \emph{all} $k$ influencers, then independently permutes the remaining $m-2$ items uniformly for each influencer. In the fixed-rank and popular-item settings, the designated rival is $c_1$; in the heterogeneous setting (no designated popular item), it is the item strictly outranking $\fav$ for the largest number of users before intervention, breaking ties by smallest item index in $\bar{\C}$.
\end{enumerate}

Because \AlgonameAgg, \AlgonameAgg++, and \AlgonameCard\ assign a single \emph{common ranking} to all influencers (\AlgonameAgg++ is exact over common rankings), they maximize combined leverage against shared or high-threshold rivals, whereas methods allowing distinct rankings (such as Sequential-exact or RivalLast's randomized middle positions) can modestly outperform them at high $\mu$ when individual influencers can overcome distinct rivals alone.

Overall, our results highlight the benefits of coalitional strategies over myopic alternatives, particularly when many users share a strong rival that no single influencer can overcome. In these settings, RivalLast (also a \emph{coalitional} heuristic) often matches our proposed methods. Under broader preference profiles, \AlgonameAgg++ and \AlgonameCard\ retain small positive mean margins over the strongest baselines across the nine networks, with performance varying by network. At higher influence strengths, Sequential-exact can outperform the common-ranking methods on aggregate rank improvement by assigning different influencers to demote different rivals.

\subsection{Fully synthetic experiments}\label{exp:synthetic}
We first test a no-network setting with $|\U|=100$ users and $W_{vu}=1$ for all $v\in \I, u\in \U$ where two rivals sit above $\fav$ for every user and all other $19$ items sit below $\fav$: shared popular item $c_1$ leads $\fav$ by approximately $\alpha k\Delta$, and a user-specific second rival from $\{c_2,\ldots,c_{21}\}$ leads $\fav$ by $\beta\Delta$. Sweeping $\alpha\in\{0.6,0.7,0.8,0.9,1.0\}$ and $\beta\in\{0.2,0.3,\ldots,1.0\}\cup\{2,3,\ldots,\alpha k\}$ yields $75$ valid configurations where $c_1$ ranks first and $\fav$ third (exact score construction in \cref{app:experiment_protocol}).

\begin{figure}[htb!]\centering
\includegraphics[width=0.94\textwidth]{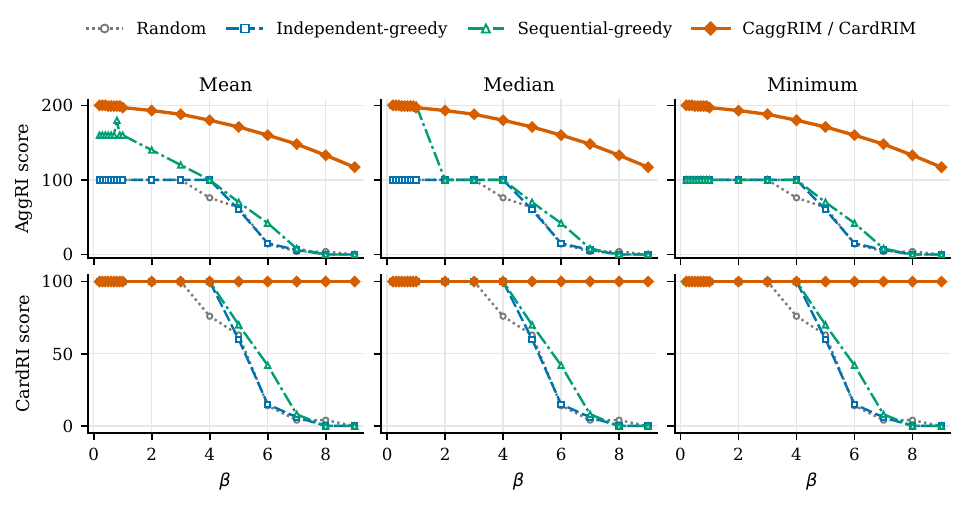}
\caption{Fully synthetic Borda grid ($n=100$, unit weights): mean, median, and minimum raw AggRI (top, out of $200$) and CardRI (bottom, out of $100$) scores across valid $\alpha$ values at each $\beta$. Curves summarize parameter configurations rather than repeated random trials.}\label{fig:aggallalphavals}
\end{figure}

\begin{figure}[htb!]\centering
\includegraphics[width=0.94\textwidth]{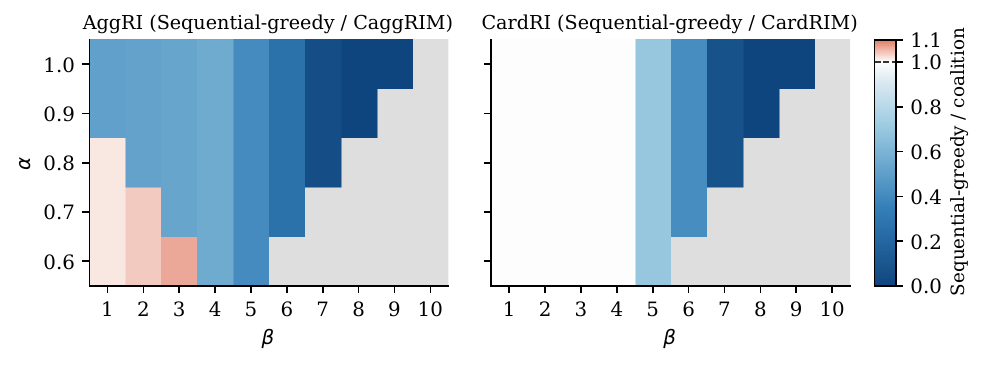}
\caption{Fully synthetic Borda grid ($n=100$, unit weights): Sequential-greedy score divided by \AlgonameAgg\ (left) or \AlgonameCard\ (right) score for integer $\beta$ on a shared linear scale ($0$ to $1.1$, neutral white at $1.0$). Blue favors our coalitional algorithms; gray cells lie outside the valid domain or have a zero denominator.}\label{fig:heatmaphighbeta}
\end{figure}

\paragraph{Findings.}
Across the $75$ valid configurations (\cref{fig:aggallalphavals,fig:heatmaphighbeta}), \AlgonameAgg\ achieves $44/9/22$ ($+29.58$ pp) against the best of Random, Independent-greedy, and Sequential-greedy (\AlgonameAgg++ matches \AlgonameAgg\ on all $75$ inputs), and \AlgonameCard\ achieves $15/60/0$ ($+12.67$ pp). Gains are largest for $\beta\ge 2$, where no single influencer can overcome either rival alone.

\subsection{Semi-synthetic network experiments: fixed-rank setup}\label{exp:semi}
We next combine synthetic innate preferences with nine observed social networks (\cref{tab:dataset_summary} in \cref{asec:exp_details}), loaded without pruning. Every user's innate ranking places $c_1$ first, $\fav$ third, and the remaining items uniformly; no local gap parameter $\beta$ is injected, so secondary rivals arise organically from random innate orderings and user-only FJ propagation. Post-FJ scores are uniformly rescaled so that the reference user's gap to $c_1$ equals $\alpha k\Delta$ with $\alpha=0.9$ (details in \cref{app:experiment_protocol}), yielding $85$ paired inputs per network ($765$ per objective across all nine networks).

\begin{figure}[htb!]\centering
\includegraphics[width=0.96\textwidth]{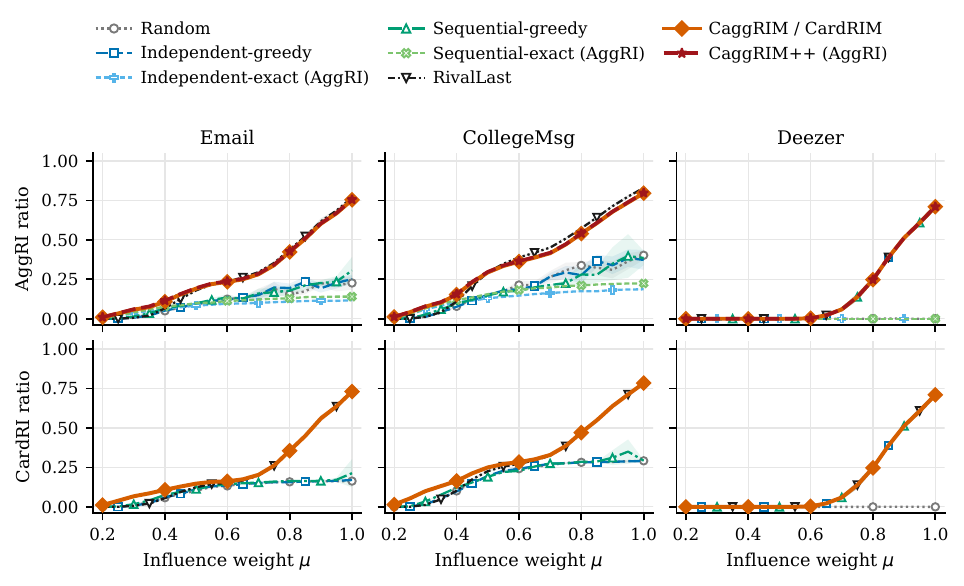}
\caption{Fixed-rank network setup on our three featured networks (Email, CollegeMsg, and Deezer) across $\mu\in\{0.20,0.25,\ldots,1.00\}$ (five-seed means and $\pm 1$ population SD) for normalized AggRI (top) and CardRI (bottom). Remaining six networks appear in \cref{fig:e6_set2,fig:e6_set3}.}\label{fig:semi:all}
\end{figure}

\paragraph{Findings.}
\Cref{fig:semi:all} shows results for Email, CollegeMsg, and Deezer.
The full nine-network results appear in
\cref{tab:e6_summary,tab:aggri_real_world,tab:cardri_real_world,fig:e6_set2,fig:e6_set3}
(\cref{asec:exp_details}).
For AggRI, \AlgonameAgg++ records $575/190/0$ wins/ties/losses
against the better of the two exact myopic baselines, with a mean
margin of $+17.14$ pp across all $765$ inputs. It wins every input
on Email, CollegeMsg, Bitcoin, and WikiVote. At $\mu=1$, it leads
both exact myopic baselines by $69$--$71$ pp on Deezer, Congress,
LastFM Asia, and Facebook, where both baselines achieve zero under
the specified lexicographic tie-breaking rule.

Against the best greedy or random baseline on each input,
\AlgonameAgg++ achieves $398/367/0$ ($+7.04$ pp), and
\AlgonameCard\ achieves $398/366/1$ ($+6.21$ pp). Both methods win
all $85$ inputs on each of Email, CollegeMsg, Bitcoin, and WikiVote.
When RivalLast is included in the baseline set, \AlgonameCard\
retains a positive overall mean margin ($312/452/1$, $+0.61$ pp),
while \AlgonameAgg++ has a slightly negative overall mean margin
($153/421/191$, $-0.19$ pp). \AlgonameAgg++ can lead RivalLast at
low-to-moderate $\mu$ and trail it at higher $\mu$. RivalLast's
competitiveness shows that coordinating the placement of a single
shared rival can capture much of the benefit of coordination in
this fixed-rank setting.

\subsection{Broader preference settings and no-network comparison}\label{exp:additional-preferences}

To test broader preference profiles without any synthetic $\beta$ parameter,
we modify our experiments and evaluate them in two setting of \emph{popular item} and \emph{heterogeneous}:\\
\noindent 
\emph{Popular-item}: where $0.8n$ users rank $c_1$ first  and every user's target rank is drawn uniformly from positions $3$--$8$.
 For the remaining $20\%$ of users, $c_1$ is placed uniformly among the available non-first positions; remaining items fill the other positions uniformly.\\
 \noindent 
\emph{Heterogeneous}:  every user draws an independent uniform permutation with no shared popular item. Post-FJ scores (or innate scores without a network) are rescaled so that the \emph{median} positive strongest-rival gap across users equals $\alpha k\Delta$ ($\alpha=0.9$; details in \cref{app:additional-preferences}). We evaluate both settings on all nine networks ($1{,}530$ inputs) and without a user network for $n\in\{100,1000\}$ ($340$ AggRI inputs).

\begin{figure}[t!]\centering
\includegraphics[width=0.92\textwidth]{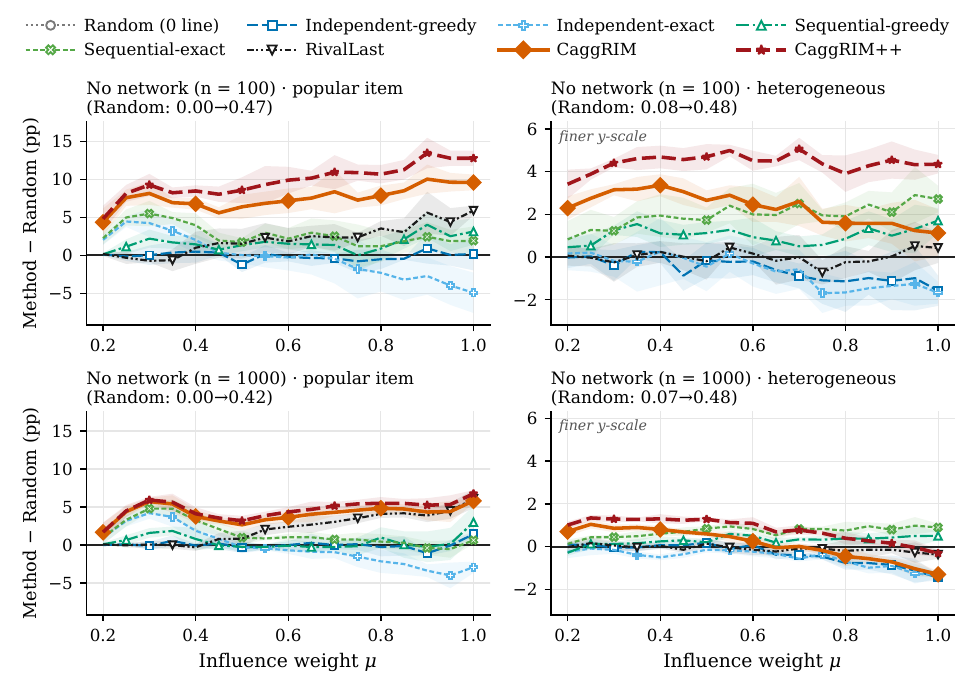}
\caption{No-network AggRI relative to Random (Method $-$ Random, in pp) versus $\mu$ for $n=100$ (top) and $n=1000$ (bottom) under popular-item (left) and heterogeneous (right, finer y-scale) preferences. The $0$ line marks Random (absolute range in subtitles); shading shows paired $\pm 1$ population SD across five seeds.}\label{fig:nonetwork:agg}
\end{figure}

\begin{figure}[p]\centering
\includegraphics[width=\textwidth]{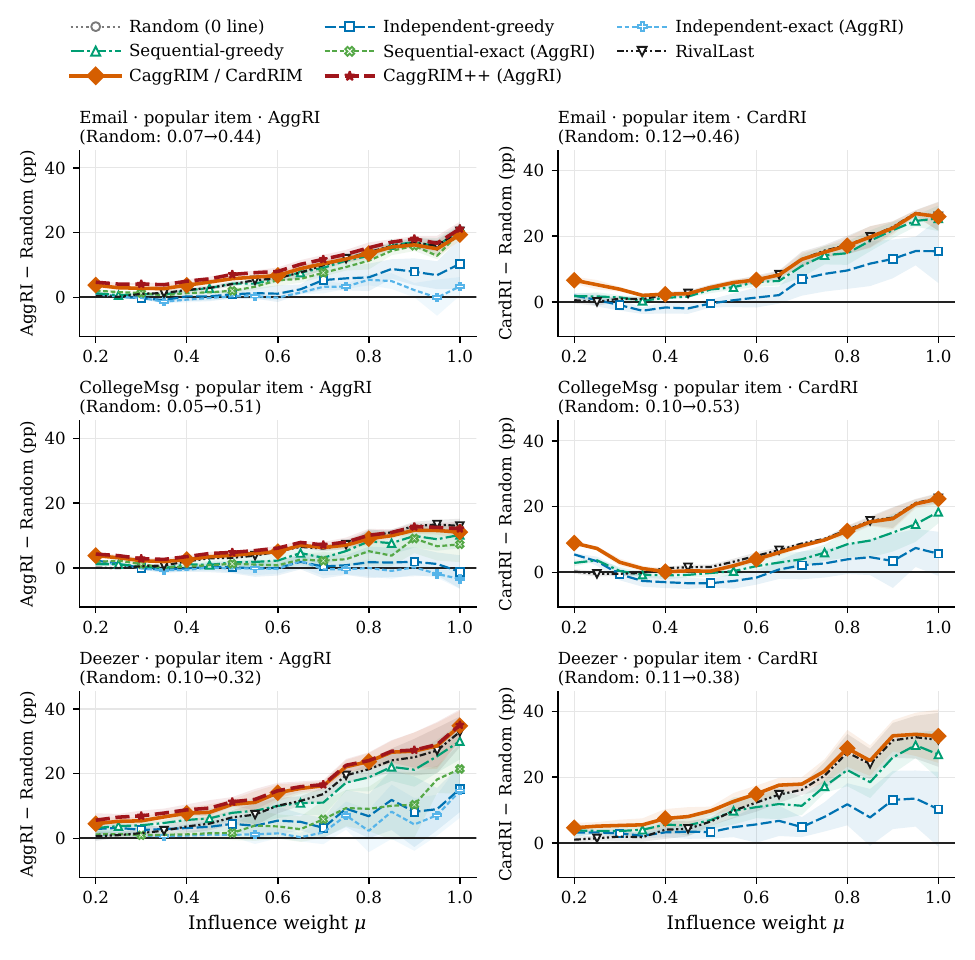}
\caption{Popular-item preference setting on our three featured networks (Email, CollegeMsg, and Deezer) across $\mu\in\{0.20,0.25,\ldots,1.00\}$ (five seeds), plotted as Method $-$ Random (pp) for AggRI (left) and CardRI (right). The horizontal line at $0$ marks Random, whose absolute ratio range from $\mu=0.20$ to $\mu=1.00$ appears in each panel subtitle; shading shows $\pm 1$ population SD of the paired per-seed difference against Random.}\label{fig:e1_pop_set1}
\end{figure}

\paragraph{Findings.}
Without a user network (\cref{fig:nonetwork:agg}, \cref{tab:nonetwork_summary}), \AlgonameAgg++ consistently improves on \AlgonameAgg, wins nearly all popular-item inputs ($85/0/0$, $+5.92$ pp at $n=100$; $83/0/2$, $+1.35$ pp at $n=1000$), and dominates heterogeneous preferences at $n=100$ ($84/1/0$, $+2.39$ pp) and low-to-moderate $\mu$ at $n=1000$ ($52/0/33$, $+0.08$ pp overall), trailing Sequential-exact only at high $\mu$ (by at most $1.21$ pp). Across all nine real networks (full tables and curves in \cref{tab:additional-preferences,tab:preference-diagnostics} and \cref{fig:e1_pop_set1,fig:e1_pop_set2,fig:e1_pop_set3,fig:e1_het_set1,fig:e1_het_set2,fig:e1_het_set3} in \cref{app:additional-preferences}), \AlgonameAgg++ achieves positive all-baseline margins under both popular-item ($499/25/241$, $+0.63$ pp; $+3.95$ pp vs.\ exact myopic) and heterogeneous preferences ($508/0/257$, $+0.20$ pp), with the clearest gains on Deezer, Email, CollegeMsg, GitHub, and Congress and small negative margins on LastFM Asia and WikiVote where post-FJ multi-rival density is highest; \AlgonameCard\ follows the same pattern ($+0.07$ pp popular-item; $+0.28$ pp heterogeneous).

\subsection{Extensions of   Borda to $\ell_p$ based scoring rules}

To go beyond testing our algorithms using all scoring rules equal to  Borda count and  illustrate how scoring-rule curvature affects coalitional versus non-coalitional strategies beyond linear Borda, we evaluate strictly monotone convex and concave $\ell_p$ influencer scoring rules for $p\in\{2,5,10\}$  while holding the maximum span fixed at $\Delta=21$. 

For rank positions $r=1,\ldots,m$ ($m=22$) with normalized coordinate $x=(r-1)/(m-1)\in[0,1]$, the convex rule assigns $\sigma^{\mathrm{cvx}}_p(r)=\Delta(1-x^p)^{1/p}$ (flat near the top, steep at the bottom) and the concave rule assigns $\sigma^{\mathrm{ccv}}_p(r)=\Delta\bigl(1-(1-(1-x)^p)^{1/p}\bigr)$ (steep near the top, flat at the bottom); every rule satisfies $\sigma(1)=21$, $\sigma(22)=0$, and strict monotonicity. 
Throughout this section, convexity and concavity refer to the score gap $\sigma(1)-\sigma(r)$ as a function of normalized rank $x$.

User innate scores remain unchanged (Borda on networks, synthetic score gaps on the $75$-configuration grid). We evaluate all seven rules on the $75$ valid fully synthetic configurations and on six social networks Email,
CollegeMsg, Deezer, Congress, LastFM Asia, WikiVote across all $17$ values of $\mu$ and five seeds.

\begin{figure}[h!]\centering
\includegraphics[width=0.82\textwidth]{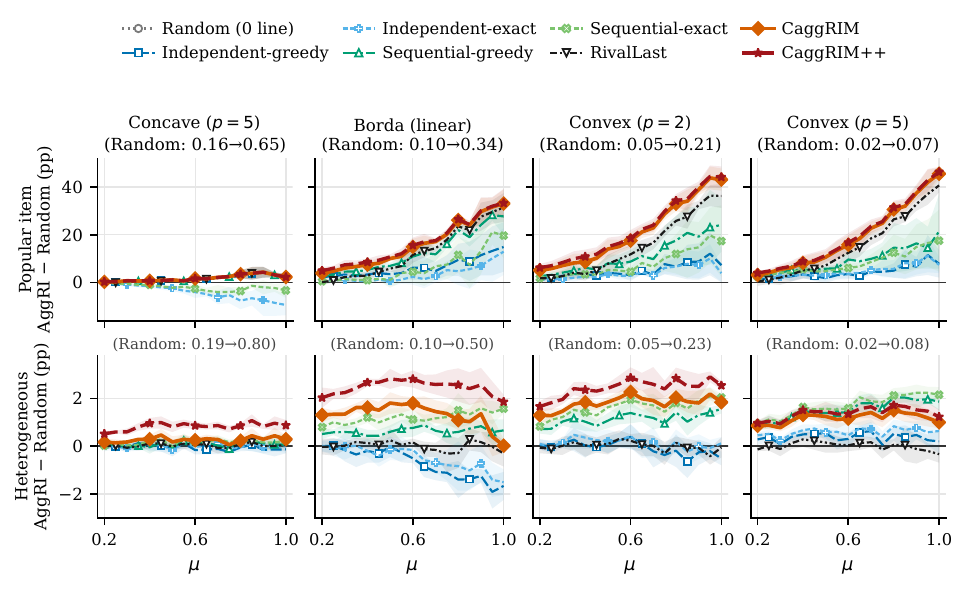}
\caption{Effect of $\ell_p$ scoring-rule curvature ($\Delta=21$) on Deezer across $\mu\in\{0.20,0.25,\ldots,1.00\}$ (AggRI, Method $-$ Random in pp; five-seed means and paired $\pm 1$ SD bands). Top (popular-item): convex $p\in\{2,5\}$ amplifies gains ($85/0/0$, $+5.76$ pp at $p=2$). Bottom (heterogeneous): \AlgonameAgg++ keeps a wide margin under Borda ($82/0/3$) and convex $p=2$ ($85/0/0$) before high-$\mu$ crossover at $p=5$.}\label{fig:lp_deezer}
\end{figure}

\paragraph{Findings }\Cref{fig:lp_deezer} shows our results for Deezer with \Cref{fig:lp_email,fig:lp_collegemsg} deffred to the appendix. \Cref{tab:lp_summary}, also deffered to the appendix, presents a summary of our findings in fully synthetic and semi-synthetic settings.  and they are deferred to the appendix \cref{app:lp-curvature}

To summarize we see the following pattern across these experiments: 
\begin{itemize}
\item \emph{Concave rules (ceiling saturation):} because position $2$ drops sharply below position $1$ (e.g., $\sigma^{\mathrm{ccv}}_{10}(2)=1.91$), almost any non-first placement overcomes moderate rivals, compressing all methods near the ceiling ($58/75$ ties on synthetic at $p=10$; $+0.06$--$+0.30$ pp AggRI and $0.00$--$+0.01$ pp CardRI on networks at $p\in\{5,10\}$).
\item \emph{Convex rules with a shared rival (amplified coordination):} demotion power concentrates at position $22$ (at $p=10$, position $21$ gives only $1.91$ differential vs.\ $21$ at position $22$), so overcoming a shared rival requires pooling influencers on the bottom slot. On the synthetic grid, \AlgonameAgg\ reaches $75/0/0$ against greedy/Random at $p\in\{5,10\}$ ($40/35/0$ vs.\ all six baselines at $p=10$) and \AlgonameCard\ climbs from $+12.67$ to $+54.47$ pp ($75/0/0$). Across the six networks (popular-item), \AlgonameAgg++ rises from $+0.68$ pp (Borda) to $+2.19$ pp at $p=2$ and $+1.43$ pp at $p=5$ ($+5.82$--$+7.49$ pp vs.\ greedy/Random), with $85/0/0$ wins on all three featured networks at $p=2$ ($+5.76$ pp Deezer, $+3.07$ pp Email, $+2.66$ pp CollegeMsg); \AlgonameCard\ rises from $+0.08$ to $+2.05$ pp.
\item \emph{Convex rules under heterogeneous preferences (moderate-curvature sweet spot):} moderate convexity ($p=2$) improves over Borda on both objectives across the six networks ($+0.36$ vs.\ $+0.29$ pp AggRI; $+1.89$ vs.\ $+0.26$ pp CardRI), lifting Email ($+0.33\to +0.43$ pp) and flipping CollegeMsg from negative to positive ($-0.04\to +0.21$ pp), while giving \AlgonameCard\ $85/0/0$ ($+3.43$ pp) on Deezer and $+2.40$ pp on Email. Stronger convexity ($p\in\{5,10\}$) reduces common-ranking AggRI ($-0.20, -0.44$ pp) because distinct-ranking baselines can target different rivals across influencers.
\end{itemize}

%% file: Source/conclusion.tex
\section{Conclusion}
This paper analyzes rank improvement in social networks by extending opinion dynamics models to ranked lists, bridging ideas from social networks, choice theory, and voting systems. Our work complements several lines of prior research at the intersection of these fields.

We have established the NP-hardness of two related problems and shown that the quality of our approximation algorithms degrades as the number of influencers increases, underscoring the computational difficulty of these problems for general scoring rules. 
One key finding of our work, shown both in our theoretical and  experiments section, is that independent and sequential exact myopic policies can be arbitrarily worse than coordinated optimization.
A natural direction for future work is to investigate these problems under more restricted classes of scoring rules, such as approval voting rules.

\paragraph{Statement of Broader Impact }Broader Impact Statement. Ranked recommendations are widely used in promotional campaigns. When users are unaware that recommendations have been coordinated to favor a particular item, such campaigns may undermine informed choice. This work builds on a substantial literature in computational social choice that studies how voters, acting individually or in coalitions, can submit strategic ballots to improve a preferred candidate’s outcome under a voting rule (e.g., Bartholdi et al., 1989; Conitzer et al., 2007). We study a related question in a networked setting, where influencers submit rankings that can change how users rank a target item. Our hardness results establish limits on computing optimal manipulation strategies, while our approximation algorithms show that coordinated promotion can still be effective. The same framework could help platforms assess their susceptibility to coordinated promotion and inform safeguards such as clear sponsorship disclosures and audits for undisclosed coordination.

%% file: Source/appexp.tex
\section{Additional Experimental Results and Protocol}\label{asec:exp_details}

\begin{figure}[p]\centering
\includegraphics[width=\textwidth]{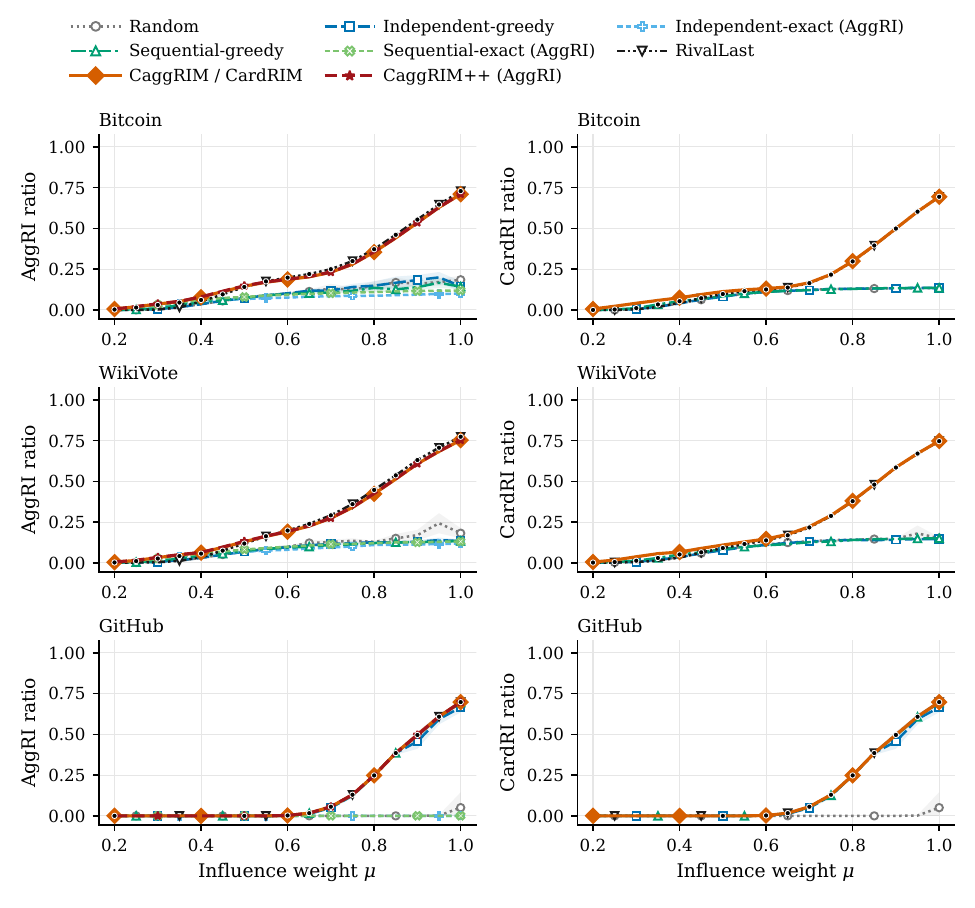}
\caption{Fixed-rank network setup on Bitcoin, WikiVote, and GitHub across $\mu\in\{0.20,0.25,\ldots,1.00\}$ for normalized AggRI (left) and CardRI (right). Method and shading conventions match \cref{fig:semi:all}.}\label{fig:e6_set2}
\end{figure}

\begin{figure}[p]\centering
\includegraphics[width=\textwidth]{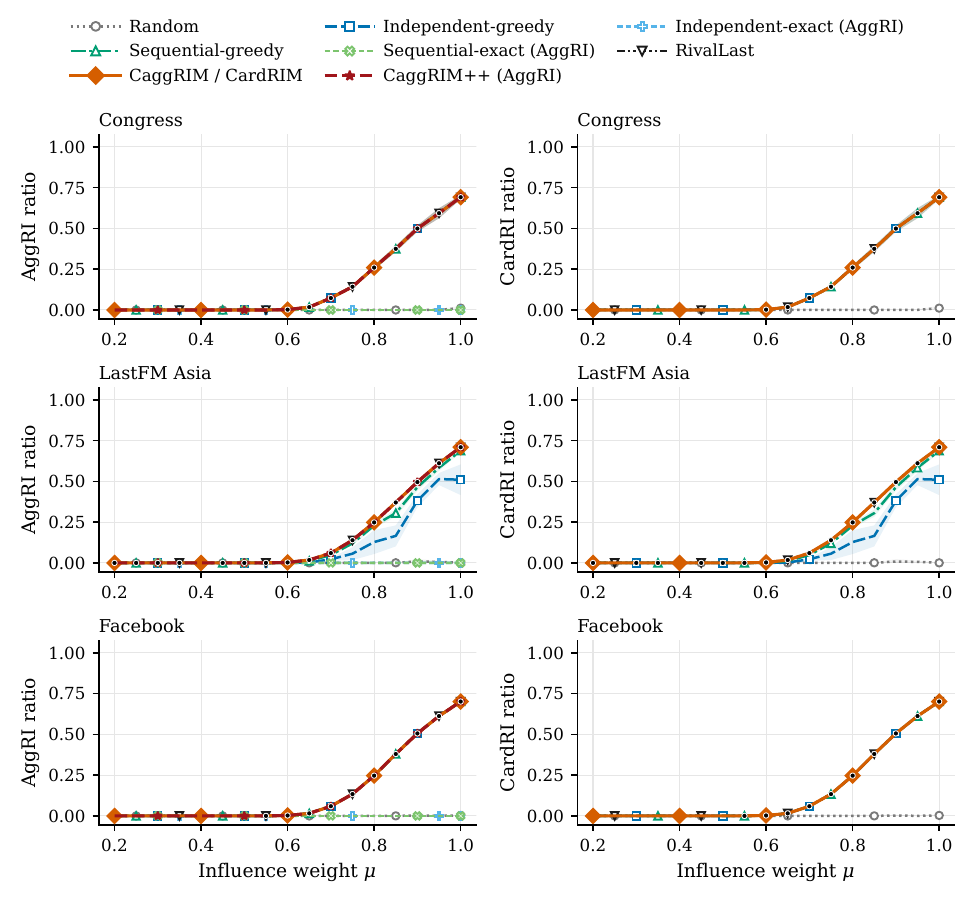}
\caption{Fixed-rank network setup on Congress, LastFM Asia, and Facebook across $\mu\in\{0.20,0.25,\ldots,1.00\}$ for normalized AggRI (left) and CardRI (right). Method and shading conventions match \cref{fig:semi:all}. On Congress and Facebook, greedy baselines and RivalLast coincide with \AlgonameAgg/\AlgonameCard\ across all $\mu$, while exact myopic baselines remain at $0.000$ throughout.}\label{fig:e6_set3}
\end{figure}

This appendix provides the complete experimental protocol (\cref{app:experiment_protocol}), full nine-network tables and figures for the fixed-rank network setup (\cref{tab:dataset_summary,tab:aggri_real_world,tab:cardri_real_world,tab:e6_summary,tab:running_time,fig:e6_set2,fig:e6_set3}), full results for the broader 22-item preference settings and no-network evaluation (\cref{app:additional-preferences}), and the scoring-rule curvature study across strictly monotone $\ell_p$ rules (\cref{app:lp-curvature}). All reported standard deviations are population standard deviations across the five random seeds on a fixed graph rather than confidence intervals over independent network samples.

\input{Source/tabledatasets}

\subsection{Experimental Protocol}\label{app:experiment_protocol}

\paragraph{Objectives, normalization, and margin definitions.}
Ranks follow the strictly-greater convention in \cref{eq:ex:rank}: items with equal scores share the same rank. Let $r^*_u(\fav\mid\U)$ denote the expressed rank of $\fav$ for user $u\in\U$ before influencer intervention. Normalized AggRI and CardRI ratios divide by the pre-intervention rank-to-first upper bounds:
\begin{equation}\label{eq:exp:norm}
\widehat{\Agg}(\Sigma)=\frac{\Agg(\fav,\Sigma)}{\sum_{u\in\U}\bigl(r^*_u(\fav\mid\U)-1\bigr)},
\qquad
\widehat{\Rank}(\Sigma)=\frac{\Rank(\fav,\Sigma)}{\bigl|\{u\in\U : r^*_u(\fav\mid\U)>1\}\bigr|},
\end{equation}
returning $0$ if the denominator is $0$. Every complete influencer assignment $\Sigma=(r_1,\ldots,r_k)$ is evaluated with all $k$ influencer contributions applied simultaneously. 

In summary tables comparing one of our methods against a baseline set $\mathcal{B}$ across $N$ paired inputs $x_1,\ldots,x_N$, let $\hat{f}_a(x_t)$ denote the normalized objective from \cref{eq:exp:norm} achieved by method $a$ on input $x_t$. A win (tie, loss) means our method exceeds 
$\max_{b\in\mathcal{B}}\hat{f}_b(x_t)$, and the \emph{mean margin} in percentage points (pp) is
\begin{equation}
 \tag{pp}
\label{eq:exp:margin}
\mathrm{Margin}_{\mathcal{B}} = \frac{100}{N}\sum_{t=1}^{N}\Bigl(\hat{f}_{\mathrm{ours}}(x_t) - \max_{b\in\mathcal{B}}\hat{f}_b(x_t)\Bigr),
\end{equation}
Fixed-rank network figures (\cref{fig:semi:all,fig:e6_set2,fig:e6_set3}) plot each method's five-seed mean normalized ratio from \cref{eq:exp:norm} with $\pm 1$ population SD shading directly. Relative-to-Random figures (\cref{fig:nonetwork:agg,fig:e1_pop_set1,fig:e1_pop_set2,fig:e1_pop_set3,fig:e1_het_set1,fig:e1_het_set2,fig:e1_het_set3,fig:lp_deezer,fig:lp_email,fig:lp_collegemsg}) plot $100\times(\bar{f}_a(\mu)-\bar{f}_{\mathrm{Random}}(\mu))$ for each method $a$ (following the per-input difference convention in \cref{eq:exp:margin}) with $\pm 1$ population SD of the paired per-seed difference against Random.

\input{figures/table-e6-summary}

\subsection{Details of baseline and algorithm implementations.}\label{app:sec:det}

For Independent-exact, Sequential-exact, and \AlgonameAgg++, exact maximum-weight matchings are computed with an exact linear assignment solver (SciPy's Jonker--Volgenant implementation), and ties among equally optimal matchings are broken deterministically by selecting the lexicographically smallest position assignment in item-index order ($c_1,c_2,\ldots,c_{21}$). In all greedy routines, ties among maximum-gain items are broken uniformly at random; if every remaining item yields zero immediate gain at the current position, the tie rule samples uniformly among remaining items that still have a strictly positive residual gap ($M[u,c]>0$, or $M^{(\kappa)}[u,c]>0$ for Sequential-greedy) for some relevant user, and otherwise uniformly among all remaining items. \AlgonameCard\ tracks uncovered users and fills unused positions uniformly once all reachable users are covered. In the fixed-rank network setup, Random, Independent-greedy, Sequential-greedy, and \AlgonameAgg/\AlgonameCard\ draw from one fixed serial random stream per seed, while RivalLast, Independent-exact, Sequential-exact, and \AlgonameAgg++, and every method in the broader preference and no-network settings, use independent deterministic streams seeded by input identifier, objective, and method name.

\input{figures/table-agg}

\paragraph{Fully synthetic protocol.}
We use $m=22$ items, $k=10$ influencers, $n=100$ users, Borda scores with maximum span $\Delta=21$, and unit influencer weights $W_{vu}=1$. User scores are constructed directly without a user network: for each user, $\fav$ receives score $20$, the popular item $c_1$ receives $20+\alpha k\Delta - 0.1$ (the small offset $0.1\ll\Delta$ ensures that at $\alpha=1$ ten unit-weight influencers strictly overcome $c_1$ rather than sitting on an exact tie), a uniformly sampled second rival from $\{c_2,\ldots,c_{21}\}$ receives $20+\beta\Delta$, and the remaining $19$ items receive a random permutation of $0,0.01,\ldots,0.18$ (keeping all scores nonnegative and strictly below $\fav$ with no innate ties). Each grid point resets a fixed random seed so rival identities and low scores are shared across $\alpha\in\{0.6,0.7,0.8,0.9,1.0\}$ and $\beta\in\{0.2,0.3,\ldots,1.0\}\cup\{2,3,\ldots,\alpha k\}$. Enforcing that $c_1$ ranks first and $\fav$ third requires $\beta<\alpha k - 0.1/\Delta$, yielding $75$ valid configurations per objective ($5$ valid $\alpha$ values for $\beta\le 5$, and $4,3,2,1$ for $\beta=6,7,8,9$, respectively); the remaining five boundary or out-of-domain configurations per objective are excluded from \cref{fig:aggallalphavals,fig:heatmaphighbeta}.

\paragraph{Network FJ evolution, calibration, and repeated seeds.}
For all semi-synthetic network experiments, graphs are loaded without pruning (\cref{tab:dataset_summary}). Let $X_0\in\mathbb{R}^{n\times m}$ store users' innate Borda score vectors $\bij_u$ ($u\in\U=\{u_1,\ldots,u_n\}$) as rows. We form the receiver-row normalized matrix $T\in\mathbb{R}^{n\times n}$ by placing each directed edge record $(u,s)$ in receiver row $u$, source column $s$ (and both entries for undirected edges), retaining any existing self-weights, and dividing each nonzero row by its sum; rows with zero total weight remain zero rows (zero neighbor contribution). This convention defines the tested linear operator without inferring causal direction from raw edge logs. User-only scores iterate $Y^{(t+1)}=\tfrac12 X_0+\tfrac12 T Y^{(t)}$ from $Y^{(0)}=X_0$, giving equal weight $\tfrac12$ to innate preferences and neighborhood averages, converging to the raw equilibrium $Y_{\mathrm{raw}}=HX_0$ with $H=\tfrac12(I-\tfrac12 T)^{-1}$. Iteration stops when $\max_{u,c}|Y^{(t+1)}_{u,c}-Y^{(t)}_{u,c}|<10^{-12}$, which serves solely as a convergence tolerance and never as a tie rule; a cap of $1{,}000$ iterations serves as a safety guard against nonconvergence, and every tested network converges below $10^{-12}$ within $50$ iterations.

In the fixed-rank setup (\cref{exp:semi}), every user's innate ranking places $c_1$ first, $\fav$ third, and the remaining items uniformly. After user-only FJ convergence, $Y_{\mathrm{raw}}$ is multiplied by the scalar $\gamma=\alpha k\Delta/(Y_{\mathrm{raw},u_1,c_1}-Y_{\mathrm{raw},u_1,\fav})$ with $\alpha=0.9$ (so the calibrated score matrix $\tilde{Y}=\gamma\,Y_{\mathrm{raw}}$ satisfies $\tilde{Y}_{u_1,c_1}-\tilde{Y}_{u_1,\fav}=\alpha k\Delta=189$), where $u_1$ is the first mapped reference user (requiring $Y_{\mathrm{raw},u_1,c_1}>Y_{\mathrm{raw},u_1,\fav}$). In the Preliminaries model \cref{eq:expressedbi}, $\bij^*_u(c\mid\U)=\tilde{Y}_{u,c}$ corresponds to user--user influence entries $W_{su}=\gamma\,H_{u,s}$ (equivalently, innate scores $\gamma\,\bij_u$ under $W_{su}=H_{u,s}$). The fixed node ordering and reference user are recorded in the replication artifacts; results are not claimed to be invariant to changing the reference user. Influencer-to-user weights $W_{vu}\sim\mathrm{Uniform}[0,2\mu]$ are drawn independently for five fixed random seeds at each of the $17$ values $\mu=0.20,0.25,\ldots,1.00$ ($765$ paired inputs per objective, or $1{,}530$ objective-specific evaluations), and influencer contributions are added once to $\tilde{Y}$ without a second FJ pass. Exact deterministic seed schedules are stored with the replication code.

\input{figures/table-card}

\paragraph{Runtimes.}
\Cref{tab:running_time} reports single-process kernel timings on two fixed LastFM Asia ($7{,}624$ users) and WikiVote ($7{,}115$ users) profiles ($m=22, k=10$), using one excluded warmup and five recorded measurements per method on an Apple M1 Pro laptop (32 GB RAM, single-threaded Python/NumPy/SciPy; exact package versions are recorded in the replication repository). Timings average $21$--$30$ ms, covering residual-matrix construction and the greedy algorithm while excluding data loading, FJ evolution, and final evaluation. 

\input{figures/table-timing}

\input{Source/appnew-results}

%% file: Source/tabledatasets.tex
\begin{table}[htb!]\centering\small
\caption{Observed graph inputs used in the semi-synthetic network experiments (our three featured networks appear first). Entries count nonzero receiver/source matrix entries before row normalization; an undirected edge is represented in both directions. No graphs are pruned.}
\label{tab:dataset_summary}
\begin{tabular}{lrrl}\toprule
Dataset & Users & Nonzero entries & Reference\\\midrule
Email & 986 & 24,929 & \citep{paranjape2017temporalmotifs}\\
CollegeMsg & 1,899 & 20,296 & \citep{PanzarasaJASIST2009CollegeMsg}\\
Deezer & 363 & 4,050 & \citep{RozemberczkiJCN2021MultiScale}\\
Bitcoin & 3,783 & 23,374 & \citep{KumarICDM2016Bitcoin}\\
WikiVote & 7,115 & 103,689 & \citep{LeskovecWWW2010WikiVote}\\
GitHub & 957 & 6,050 & \citep{RozemberczkiJCN2021MultiScale}\\
Congress & 475 & 13,289 & \citep{HillSciData2023Congress}\\
LastFM Asia & 7,624 & 55,612 & \citep{RozemberczkiCIKM2020LastFM}\\
Facebook & 4,039 & 176,468 & \citep{McAuleyNIPS2012Facebook}\\
\bottomrule\end{tabular}\end{table}
Email and CollegeMsg aggregate repeated directed records by frequency. Bitcoin ratings are mapped from the observed range to $[0,1]$, keeping the last duplicate rating and removing zero-weight entries. Congress uses its supplied edge weights. For the multi-graph Deezer and GitHub benchmarks, we select the first graph with the largest node count; Facebook and LastFM Asia use their supplied undirected graphs. Raw input hashes, graph transformations, and node orderings are recorded in the replication materials.

%% file: figures/table-e6-summary.tex
\begin{table}[htb!]\centering\scriptsize\setlength{\tabcolsep}{3.4pt}
\caption{Fixed-rank network setup across all 17 influence weights ($\mu=0.20,0.25,\ldots,1.00$; 85 inputs per network, 765 per objective). Each entry reports per-input win/tie/loss counts and mean margin in percentage points (pp): $100$ times the average per-input difference between our method and the highest-scoring baseline in the stated group. \textit{Exact myopic} comprises Independent-exact and Sequential-exact; \textit{Greedy/Rand.} comprises Random, Independent-greedy, and Sequential-greedy; \textit{All} adds the informed heuristic RivalLast. Signed values of $+$0.00 or $-$0.00 indicate nonzero margins smaller than $0.005$ pp (e.g., GitHub CardRI trails on one user in one of 85 inputs).}
\label{tab:e6_summary}
\begin{tabular}{lccccc}\toprule
 & \multicolumn{3}{c}{CaggRIM++ (AggRI)} & \multicolumn{2}{c}{CardRIM (CardRI)}\\
\cmidrule(lr){2-4}\cmidrule(lr){5-6}
Dataset & vs.\ Exact myopic & vs.\ Greedy/Rand. & vs.\ All baselines & vs.\ Greedy/Rand. & vs.\ All baselines\\\midrule
Email & 85/0/0 (+19.48) & 85/0/0 (+15.36) & 43/0/42 (+0.37) & 85/0/0 (+13.55) & 67/18/0 (+1.57)\\
CollegeMsg & 85/0/0 (+21.35) & 85/0/0 (+15.32) & 34/0/51 ($-$1.05) & 85/0/0 (+13.15) & 77/8/0 (+1.95)\\
Deezer & 44/41/0 (+15.83) & 0/85/0 (0.00) & 0/85/0 (0.00) & 0/85/0 (0.00) & 0/85/0 (0.00)\\
Bitcoin & 85/0/0 (+16.72) & 85/0/0 (+14.26) & 35/0/50 ($-$0.48) & 85/0/0 (+12.75) & 80/5/0 (+0.97)\\
WikiVote & 85/0/0 (+18.46) & 85/0/0 (+17.13) & 37/0/48 ($-$0.54) & 85/0/0 (+15.14) & 85/0/0 (+0.96)\\
GitHub & 45/40/0 (+15.53) & 11/74/0 (+0.09) & 0/85/0 (0.00) & 11/73/1 (+0.09) & 0/84/1 ($-$0.00)\\
Congress & 44/41/0 (+15.62) & 0/85/0 (0.00) & 0/85/0 (0.00) & 0/85/0 (0.00) & 0/85/0 (0.00)\\
LastFM Asia & 54/31/0 (+15.62) & 47/38/0 (+1.20) & 4/81/0 (+0.00) & 47/38/0 (+1.20) & 3/82/0 (+0.00)\\
Facebook & 48/37/0 (+15.63) & 0/85/0 (0.00) & 0/85/0 (0.00) & 0/85/0 (0.00) & 0/85/0 (0.00)\\
\midrule
\textbf{All 9 networks} & 575/190/0 (+17.14) & 398/367/0 (+7.04) & 153/421/191 ($-$0.19) & 398/366/1 (+6.21) & 312/452/1 (+0.61)\\
\bottomrule\end{tabular}
\end{table}

%% file: figures/table-agg.tex
\begin{table}[htb!]\centering\scriptsize\setlength{\tabcolsep}{2.1pt}
\caption{AggRI ratio at $\mu=1$ in the fixed-rank network setup: mean (population SD) over five seeds across all eight methods (our three featured networks appear first). Column abbreviations: \textit{Ind-gr}/\textit{Seq-gr} denote Independent-/Sequential-greedy; \textit{Ind-ex}/\textit{Seq-ex} denote Independent-/Sequential-exact. Boldface marks the largest observed mean in each row; ties within $10^{-12}$ are bold together. Exact myopic policies optimize one influencer at a time and can trail greedy baselines when no single influencer can overcome a rival alone; \textit{RivalLast} is an informed coordinated heuristic.}
\label{tab:aggri_real_world}
\begin{tabular}{lrrrrrrrr}\toprule
Dataset & Random & Ind-gr & Ind-ex & Seq-gr & Seq-ex & RivalLast & CaggRIM & CaggRIM++\\\midrule
Email & 0.227 (.043) & 0.251 (.028) & 0.117 (.003) & 0.306 (.086) & 0.140 (.001) & \textbf{0.768 (.011)} & 0.754 (.011) & 0.755 (.011)\\
CollegeMsg & 0.402 (.028) & 0.373 (.063) & 0.186 (.004) & 0.385 (.045) & 0.224 (.000) & \textbf{0.829 (.005)} & 0.796 (.005) & 0.798 (.006)\\
Deezer & 0.000 (.000) & \textbf{0.710 (.017)} & 0.000 (.000) & \textbf{0.710 (.017)} & 0.000 (.000) & \textbf{0.710 (.017)} & \textbf{0.710 (.017)} & \textbf{0.710 (.017)}\\
Bitcoin & 0.185 (.025) & 0.146 (.032) & 0.101 (.002) & 0.143 (.015) & 0.119 (.001) & \textbf{0.729 (.004)} & 0.710 (.005) & 0.712 (.005)\\
WikiVote & 0.182 (.031) & 0.134 (.011) & 0.119 (.003) & 0.135 (.006) & 0.131 (.001) & \textbf{0.774 (.002)} & 0.753 (.002) & 0.754 (.002)\\
GitHub & 0.051 (.094) & 0.666 (.030) & 0.001 (.001) & 0.695 (.010) & 0.001 (.001) & \textbf{0.698 (.012)} & \textbf{0.698 (.012)} & \textbf{0.698 (.012)}\\
Congress & 0.011 (.015) & \textbf{0.692 (.012)} & 0.000 (.000) & \textbf{0.692 (.012)} & 0.000 (.000) & \textbf{0.692 (.012)} & \textbf{0.692 (.012)} & \textbf{0.692 (.012)}\\
LastFM Asia & 0.001 (.000) & 0.510 (.094) & 0.000 (.000) & 0.688 (.009) & 0.000 (.000) & \textbf{0.710 (.005)} & \textbf{0.710 (.005)} & \textbf{0.710 (.005)}\\
Facebook & 0.003 (.004) & \textbf{0.702 (.007)} & 0.000 (.000) & \textbf{0.702 (.007)} & 0.000 (.000) & \textbf{0.702 (.007)} & \textbf{0.702 (.007)} & \textbf{0.702 (.007)}\\
\bottomrule\end{tabular}
\end{table}

%% file: figures/table-card.tex
\begin{table}[htb!]\centering\small\setlength{\tabcolsep}{5pt}
\caption{CardRI ratio at $\mu=1$ in the fixed-rank network setup: mean (population SD) over five seeds across all five methods (\textit{Ind-greedy}/\textit{Seq-greedy}: Independent-/Sequential-greedy). Boldface marks the largest observed mean in each row; ties within $10^{-12}$ are bold together.}
\label{tab:cardri_real_world}
\begin{tabular}{lrrrrr}\toprule
Dataset & Random & Ind-greedy & Seq-greedy & RivalLast & CardRIM\\\midrule
Email & 0.163 (0.001) & 0.170 (0.007) & 0.213 (0.089) & \textbf{0.731 (0.013)} & \textbf{0.731 (0.013)}\\
CollegeMsg & 0.292 (0.006) & 0.291 (0.004) & 0.293 (0.004) & 0.784 (0.008) & \textbf{0.784 (0.008)}\\
Deezer & 0.000 (0.000) & \textbf{0.710 (0.017)} & \textbf{0.710 (0.017)} & \textbf{0.710 (0.017)} & \textbf{0.710 (0.017)}\\
Bitcoin & 0.135 (0.001) & 0.134 (0.001) & 0.135 (0.001) & 0.694 (0.005) & \textbf{0.695 (0.005)}\\
WikiVote & 0.152 (0.006) & 0.147 (0.004) & 0.151 (0.002) & 0.747 (0.002) & \textbf{0.748 (0.002)}\\
GitHub & 0.051 (0.094) & 0.666 (0.030) & 0.695 (0.009) & \textbf{0.698 (0.012)} & \textbf{0.698 (0.012)}\\
Congress & 0.011 (0.015) & \textbf{0.692 (0.012)} & \textbf{0.692 (0.012)} & \textbf{0.692 (0.012)} & \textbf{0.692 (0.012)}\\
LastFM Asia & 0.001 (0.000) & 0.510 (0.094) & 0.688 (0.009) & \textbf{0.710 (0.005)} & \textbf{0.710 (0.005)}\\
Facebook & 0.003 (0.004) & \textbf{0.702 (0.007)} & \textbf{0.702 (0.007)} & \textbf{0.702 (0.007)} & \textbf{0.702 (0.007)}\\
\bottomrule\end{tabular}
\end{table}

%% file: figures/table-timing.tex
\begin{table}[htb!]\centering\small
\caption{Runtimes  in milliseconds (five measurements per method
). Inputs have 22 items and 10 influencers. Timing includes the greedy routine and matrix construction, and excludes profile preparation, FJ and evaluation.}
\label{tab:running_time}
\begin{tabular}{lr|rrrr|rrrr}\toprule
 & & \multicolumn{4}{c|}{CaggRIM} & \multicolumn{4}{c}{CardRIM}\\
Dataset & Users & Mean & Min & Max & SD & Mean & Min & Max & SD\\\midrule
LastFM Asia & 7624 & 29.75 & 28.26 & 30.66 & 0.85 & 22.30 & 21.89 & 23.07 & 0.45\\
WikiVote & 7115 & 26.86 & 25.74 & 27.74 & 0.70 & 20.88 & 19.13 & 22.52 & 1.19\\
\bottomrule\end{tabular}
\end{table}

%% file: Source/appnew-results.tex
\subsection{Broader 22-item preference settings and no-network results}\label{app:additional-preferences}

This subsection documents the full nine-network evaluation of the popular-item and heterogeneous preference settings (\cref{exp:additional-preferences}) together with the no-network AggRI comparison.

\paragraph{Preferences, calibration, and absence of $\beta$.}
All runs use $m=22$ items, $k=10$ influencers, Borda scores, five fixed random seeds per $\mu$, and all $17$ influence weights $\mu\in\{0.20,0.25,\ldots,1.00\}$, giving $85$ inputs per network per setting ($1{,}530$ nine-network inputs total) and $85$ inputs per population size per setting without a network ($340$ no-network AggRI inputs).

Neither generator introduces the synthetic gap parameters $\alpha$ and $\beta$: local rivals above $\fav$ emerge directly from the random innate orderings and, in the network runs, from user-only FJ mixing (\cref{app:experiment_protocol}). To calibrate score magnitudes without relying on a single user whose rival gap can be zero or near-zero when preferences vary, we multiply the raw post-FJ scores $Y_{\mathrm{raw}}$ (or $X_0$ when no network is present) by a single scalar $\gamma$ so that the \emph{median} positive gap $\max_{c\in\bar{\C}}(Y_{\mathrm{raw},u,c}-Y_{\mathrm{raw},u,\fav})$ across users with at least one rival equals $\alpha k\Delta$ ($\alpha=0.9$, giving $189$ for Borda), yielding $\tilde{Y}=\gamma\,Y_{\mathrm{raw}}$ (or $\tilde{Y}=\gamma\,X_0$). Influencer-to-user weights $W_{vu}\sim\mathrm{Uniform}[0,2\mu]$ are drawn independently for each $(\text{graph},\text{seed},\mu)$ and shared across both preference settings at the same $\mu$; different $\mu$ values use distinct weight draws.

\input{figures/table-preference-diagnostics}

\begin{figure}[p]\centering
\includegraphics[width=\textwidth]{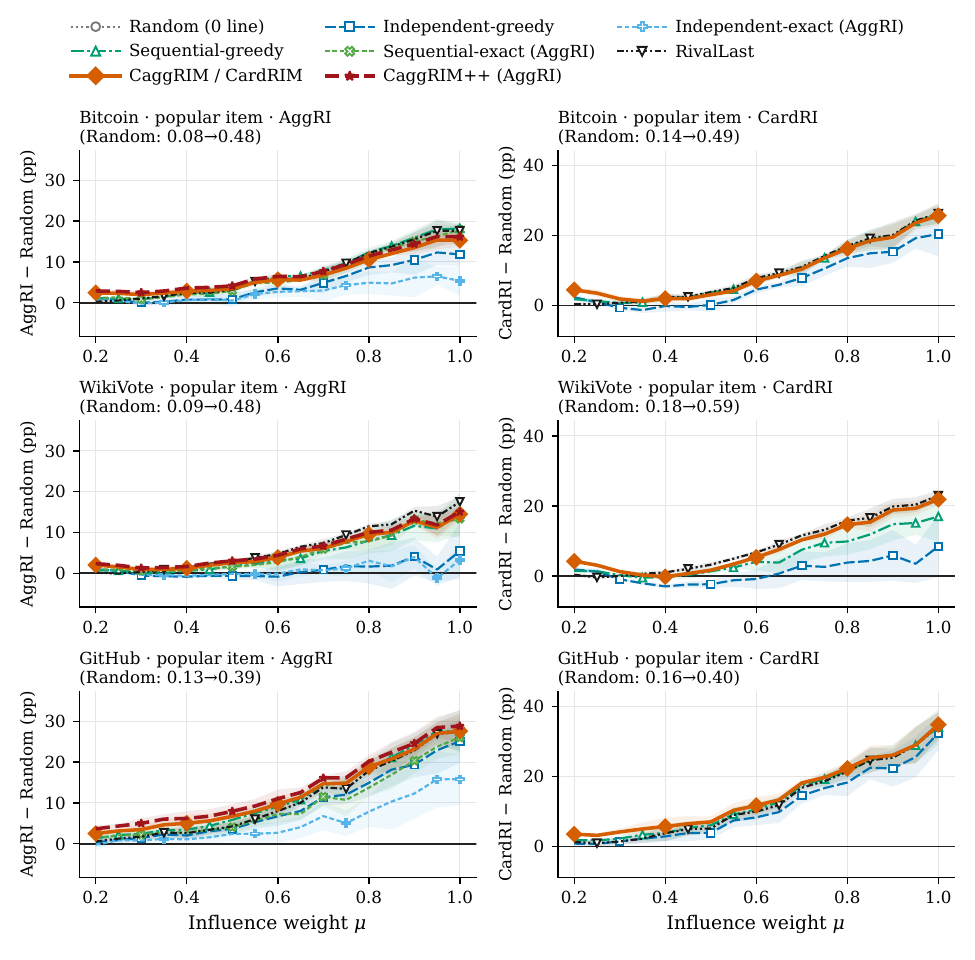}
\caption{Popular-item preference setting on Bitcoin, WikiVote, and GitHub across $\mu\in\{0.20,0.25,\ldots,1.00\}$ (five seeds), plotted as Method $-$ Random (pp). Conventions match \cref{fig:e1_pop_set1}.}\label{fig:e1_pop_set2}
\end{figure}

\begin{figure}[p]\centering
\includegraphics[width=\textwidth]{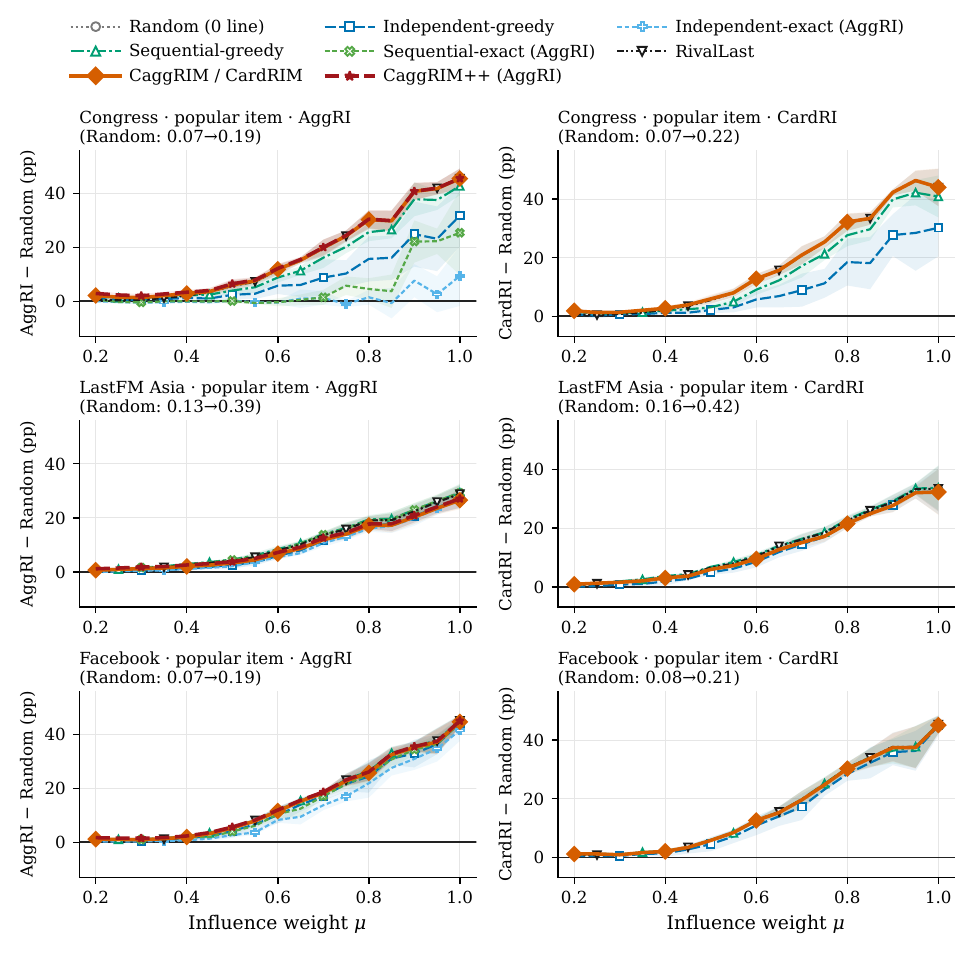}
\caption{Popular-item preference setting on Congress, LastFM Asia, and Facebook across $\mu\in\{0.20,0.25,\ldots,1.00\}$ (five seeds), plotted as Method $-$ Random (pp). Conventions match \cref{fig:e1_pop_set1}.}\label{fig:e1_pop_set3}
\end{figure}

\begin{figure}[p]\centering
\includegraphics[width=\textwidth]{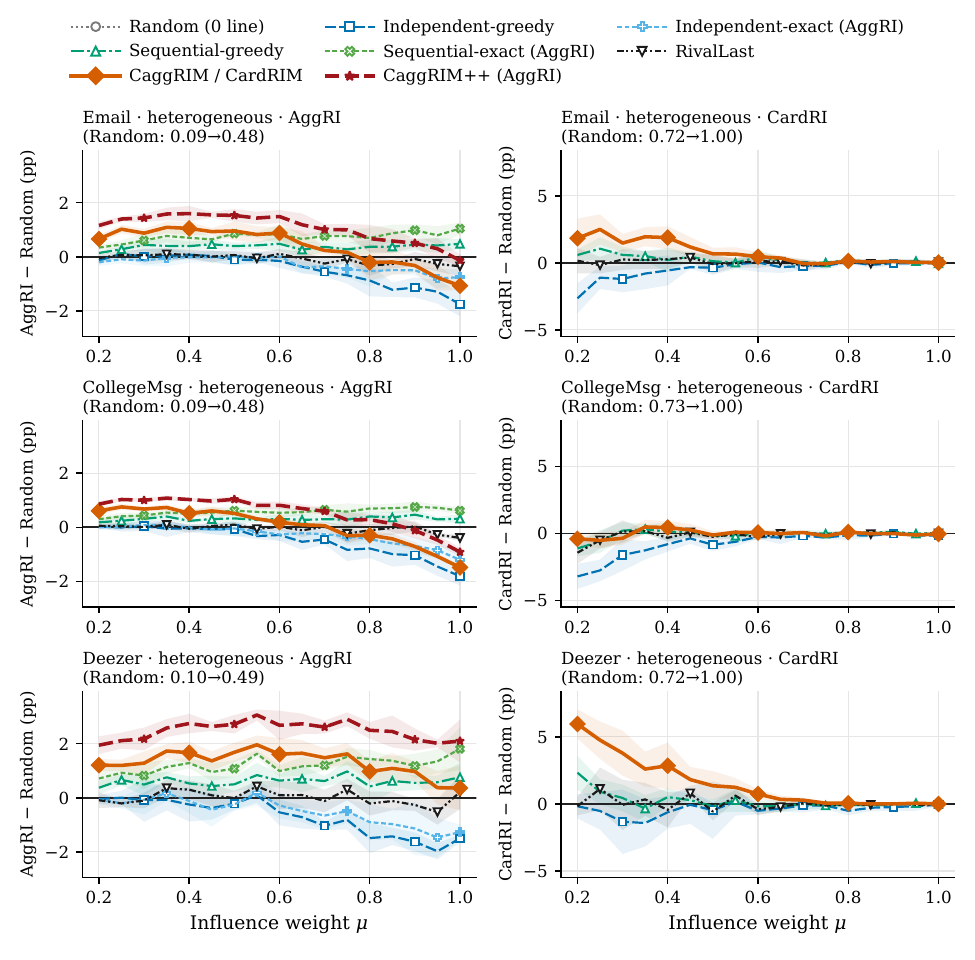}
\caption{Heterogeneous preference setting on our three featured networks (Email, CollegeMsg, and Deezer) across $\mu\in\{0.20,0.25,\ldots,1.00\}$ (five seeds), plotted as Method $-$ Random (pp) for AggRI (left) and CardRI (right). Conventions match \cref{fig:e1_pop_set1}.}\label{fig:e1_het_set1}
\end{figure}

\begin{figure}[p]\centering
\includegraphics[width=\textwidth]{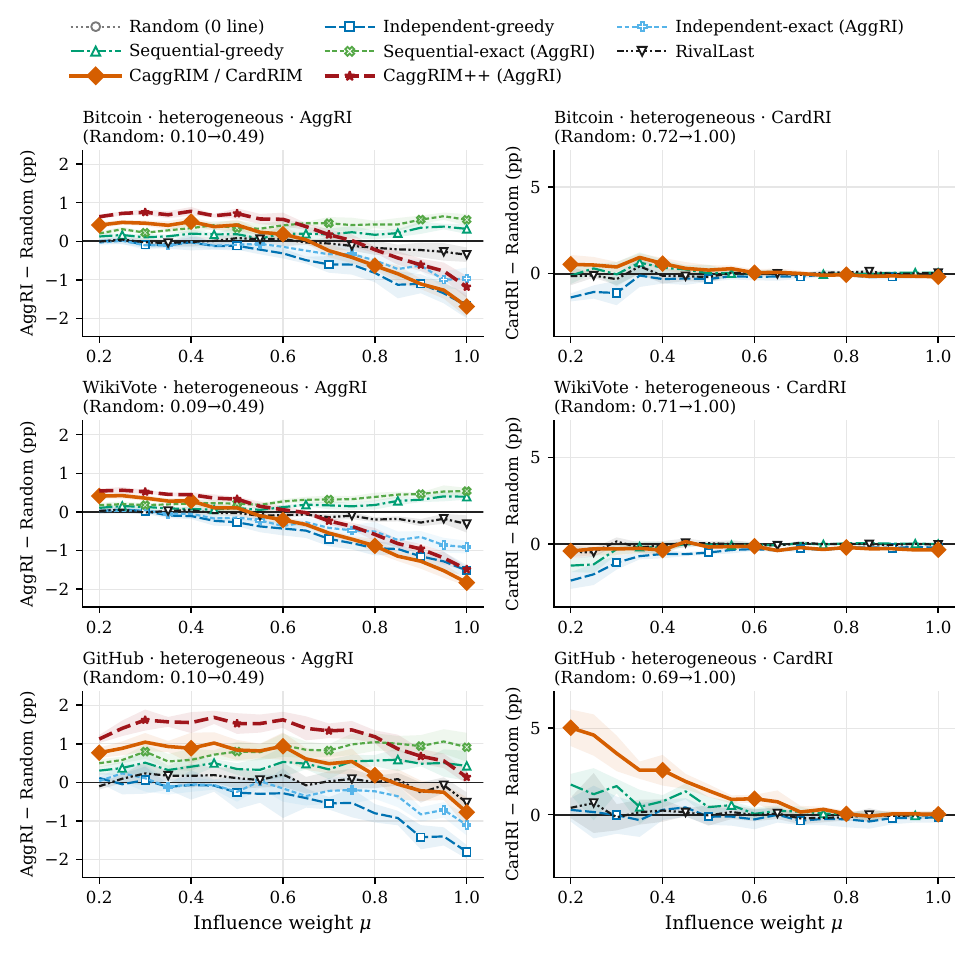}
\caption{Heterogeneous preference setting on Bitcoin, WikiVote, and GitHub across $\mu\in\{0.20,0.25,\ldots,1.00\}$ (five seeds), plotted as Method $-$ Random (pp). Conventions match \cref{fig:e1_pop_set1}.}\label{fig:e1_het_set2}
\end{figure}

\begin{figure}[p]\centering
\includegraphics[width=\textwidth]{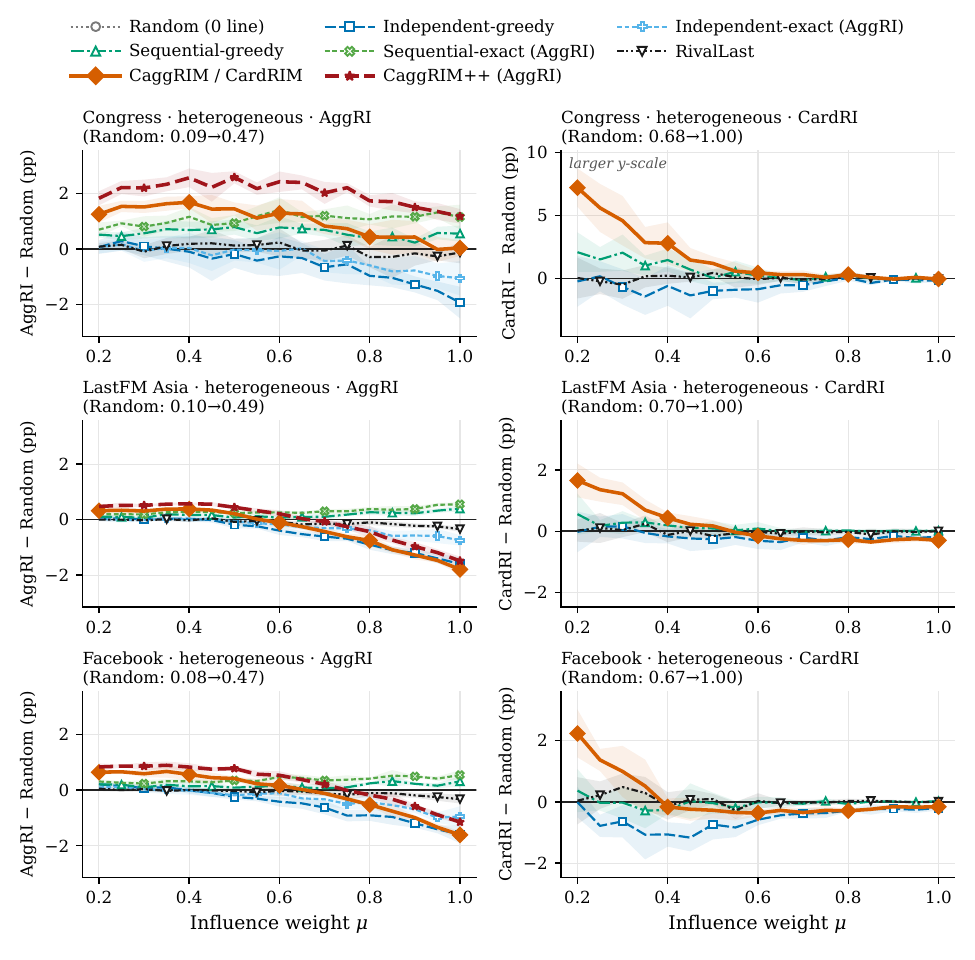}
\caption{Heterogeneous preference setting on Congress, LastFM Asia, and Facebook across $\mu\in\{0.20,0.25,\ldots,1.00\}$ (five seeds), plotted as Method $-$ Random (pp). Conventions match \cref{fig:e1_pop_set1}.}\label{fig:e1_het_set3}
\end{figure}

\paragraph{Diagnostics, tables, and figures.}
\Cref{tab:preference-diagnostics} reports post-FJ rival counts across all nine graphs, showing that user-only FJ evolution leaves $3.2$--$48.0\%$ of users with $\ge 2$ rivals in the popular-item setting (highest on WikiVote and CollegeMsg) and $86.8$--$95.3\%$ in the heterogeneous setting. \Cref{tab:additional-preferences} gives full nine-network win/tie/loss counts and mean margins against all baselines; \cref{tab:nonetwork_summary} summarizes the no-network AggRI evaluation across all four baseline groups.
 \Cref{fig:e1_pop_set1,fig:e1_pop_set2,fig:e1_pop_set3,fig:e1_het_set1,fig:e1_het_set2,fig:e1_het_set3} present all nine networks under popular-item and heterogeneous preferences using the Method $-$ Random (pp) view---ordered with our three featured networks (Email, CollegeMsg, and Deezer) first---so small method separations remain clearly visible.

\input{figures/table-additional-preferences}
\input{figures/table-nonetwork-summary}

\clearpage

\subsection{Effect of Influencer Scoring-Rule Curvature (\texorpdfstring{$\ell_p$}{ell-p})}\label{app:lp-curvature}


\input{figures/table-lp-summary}

\begin{figure}[p]\centering
\includegraphics[width=0.88\textwidth]{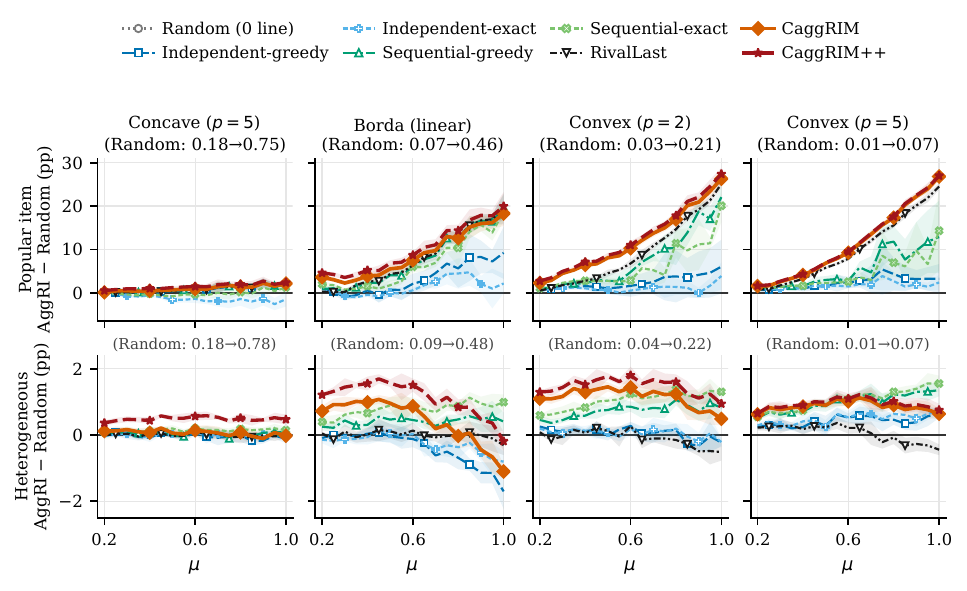}
\caption{Effect of influencer scoring-rule curvature ($\ell_p$) on our featured network Email across $\mu\in\{0.20,0.25,\ldots,1.00\}$ (AggRI, Method $-$ Random in pp; five-seed means and paired $\pm 1$ SD bands). Conventions match \cref{fig:lp_deezer}: popular-item gains amplify under convex $p\in\{2,5\}$ ($85/0/0$, $+3.07$ pp at $p=2$), while heterogeneous preferences peak at moderate convexity ($p=2$, $+0.43$ pp) before crossover at $p=5$.}\label{fig:lp_email}

\vspace{1.2em}
\includegraphics[width=0.88\textwidth]{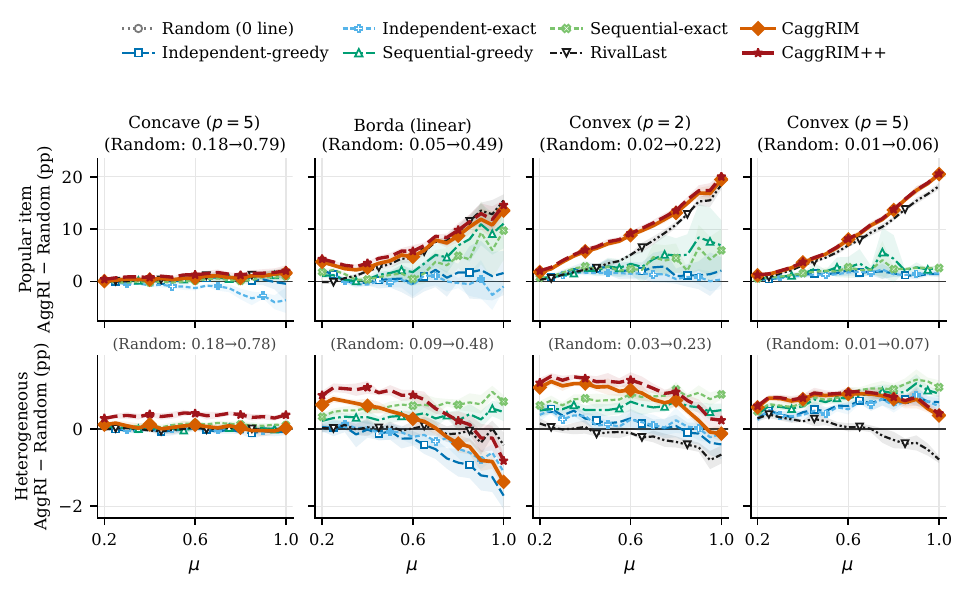}
\caption{Effect of influencer scoring-rule curvature ($\ell_p$) on our featured network CollegeMsg across $\mu\in\{0.20,0.25,\ldots,1.00\}$ (AggRI, Method $-$ Random in pp; five-seed means and paired $\pm 1$ SD bands). Conventions match \cref{fig:lp_deezer}: popular-item gains reach $85/0/0$ ($+2.66$ pp) at convex $p=2$, and under heterogeneous preferences moderate convexity ($p=2$) lifts \AlgonameAgg++ above Random across all $\mu$ ($-0.04\to +0.21$ pp vs.\ all baselines).}\label{fig:lp_collegemsg}
\end{figure}
\clearpage

%% file: figures/table-preference-diagnostics.tex
\begin{table}[htb!]\centering\scriptsize\setlength{\tabcolsep}{4pt}
\caption{Post-FJ rival-count diagnostics (min--max ranges across five seeds on all nine graphs in the broader 22-item preference settings, percent of users). A rival is an item scoring strictly above the target $\fav$ after user-only FJ convergence. \textit{No rival} counts users whose target is ranked first (possibly tied); \textit{One rival} and $\geq 2$ \textit{rivals} partition the remaining users. \textit{Pop.-only} is the subset of one-rival users whose sole rival is $c_1$ (in the heterogeneous setting, where no popular item is designated, $c_1$ is simply the first competing item in $\bar{\C}$). All user-only FJ runs converge below $10^{-12}$ within 50 iterations.}
\label{tab:preference-diagnostics}
\begin{tabular}{l|rrrr|rrrr}\toprule
 & \multicolumn{4}{c|}{Popular-item setting} & \multicolumn{4}{c}{Heterogeneous setting}\\
Dataset & No rival & One rival & $\geq 2$ rivals & Pop.-only & No rival & One rival & $\geq 2$ rivals & Pop.-only\\\midrule
Email & 9.4--10.3 & 57.8--60.4 & 29.6--32.7 & 55.2--58.3 & 3.2--5.4 & 3.9--5.1 & 90.5--92.3 & 0.1--0.5\\
CollegeMsg & 7.3--8.7 & 47.7--50.1 & 42.7--44.0 & 45.3--48.0 & 3.5--4.6 & 4.1--5.3 & 90.6--92.4 & 0.2--0.4\\
Deezer & 6.3--16.3 & 65.6--75.2 & 11.0--25.1 & 62.3--71.6 & 1.7--4.1 & 3.0--5.0 & 90.9--95.3 & 0.0--0.3\\
Bitcoin & 8.3--10.4 & 53.7--56.0 & 33.6--37.9 & 50.5--53.0 & 3.4--4.9 & 4.1--4.5 & 90.6--92.3 & 0.1--0.3\\
WikiVote & 7.0--7.7 & 44.6--45.8 & 47.1--48.0 & 41.1--42.0 & 3.8--4.8 & 4.1--5.0 & 90.2--91.8 & 0.2--0.3\\
GitHub & 9.7--13.9 & 58.4--67.1 & 23.2--30.4 & 55.2--62.4 & 3.3--7.1 & 4.7--6.1 & 86.8--91.7 & 0.0--0.4\\
Congress & 11.4--15.2 & 78.5--84.0 & 3.2--9.7 & 77.1--81.9 & 4.6--6.1 & 4.2--5.5 & 88.8--90.9 & 0.0--0.2\\
LastFM Asia & 10.1--10.8 & 63.9--65.8 & 24.0--25.9 & 60.7--61.7 & 3.9--4.7 & 4.0--4.8 & 90.9--92.0 & 0.1--0.3\\
Facebook & 12.2--12.7 & 78.8--80.4 & 6.9--8.7 & 77.0--78.6 & 3.4--4.9 & 3.7--5.1 & 90.2--92.9 & 0.1--0.3\\
\bottomrule\end{tabular}
\end{table}

%% file: figures/table-additional-preferences.tex
\begin{table}[htb!]\centering\footnotesize\setlength{\tabcolsep}{5pt}
\caption{Broader 22-item preference settings across all nine networks and 17 influence weights ($\mu=0.20,0.25,\ldots,1.00$; 85 inputs per network, 765 per setting). Each entry reports per-input win/tie/loss counts and mean margin (pp) against the per-input maximum over all applicable baselines (six for AggRI: Random, Independent-greedy, Sequential-greedy, Independent-exact, Sequential-exact, and RivalLast; four for CardRI: the greedy/Random baselines and RivalLast). Because AggRI faces more baselines, AggRI and CardRI win rates are not directly comparable.}
\label{tab:additional-preferences}
\begin{tabular}{lccc}\toprule
Dataset & CaggRIM & CaggRIM++ & CardRIM\\\midrule
\multicolumn{4}{l}{\textit{Popular-item setting (80\% popular-first, target in positions 3--8)}}\\\midrule
Email & 51/1/33 (+0.30) & 79/0/6 (+1.68) & 43/6/36 (+0.50)\\
CollegeMsg & 53/1/31 (+0.01) & 67/0/18 (+0.89) & 22/1/62 (+0.02)\\
Deezer & 81/4/0 (+1.79) & 85/0/0 (+2.53) & 79/5/1 (+1.42)\\
Bitcoin & 32/0/53 ($-$0.79) & 44/1/40 ($-$0.04) & 18/0/67 ($-$0.27)\\
WikiVote & 19/0/66 ($-$1.02) & 34/0/51 ($-$0.52) & 16/0/69 ($-$0.73)\\
GitHub & 52/4/29 (+0.37) & 82/1/2 (+1.68) & 61/4/20 (+0.77)\\
Congress & 45/28/12 (+0.19) & 64/21/0 (+0.53) & 40/40/5 (+0.18)\\
LastFM Asia & 3/1/81 ($-$1.63) & 12/1/72 ($-$1.09) & 5/1/79 ($-$0.98)\\
Facebook & 6/1/78 ($-$0.40) & 32/1/52 ($-$0.01) & 8/1/76 ($-$0.25)\\
\textbf{All 9 networks (popular)} & 342/40/383 ($-$0.13) & 499/25/241 (+0.63) & 292/58/415 (+0.07)\\\midrule
\multicolumn{4}{l}{\textit{Heterogeneous setting (uniform random permutations)}}\\\midrule
Email & 40/0/45 ($-$0.36) & 63/0/22 (+0.33) & 42/13/30 (+0.36)\\
CollegeMsg & 28/1/56 ($-$0.53) & 51/0/34 ($-$0.04) & 21/5/59 ($-$0.18)\\
Deezer & 54/0/31 (+0.09) & 82/0/3 (+1.26) & 46/37/2 (+0.95)\\
Bitcoin & 32/0/53 ($-$0.56) & 46/0/39 ($-$0.20) & 30/3/52 ($-$0.02)\\
WikiVote & 23/1/61 ($-$0.69) & 36/0/49 ($-$0.44) & 6/2/77 ($-$0.31)\\
GitHub & 38/0/47 ($-$0.31) & 65/0/20 (+0.43) & 63/6/16 (+0.83)\\
Congress & 44/0/41 ($-$0.08) & 79/0/6 (+0.96) & 37/37/11 (+0.93)\\
LastFM Asia & 32/0/53 ($-$0.63) & 41/0/44 ($-$0.36) & 29/1/55 (+0.02)\\
Facebook & 36/0/49 ($-$0.45) & 45/0/40 ($-$0.12) & 20/0/65 ($-$0.07)\\
\textbf{All 9 networks (heterog.)} & 327/2/436 ($-$0.39) & 508/0/257 (+0.20) & 294/104/367 (+0.28)\\
\bottomrule\end{tabular}
\end{table}

%% file: figures/table-nonetwork-summary.tex
\begin{table}[htb!]\centering\scriptsize\setlength{\tabcolsep}{3.4pt}
\caption{No-network AggRI comparison across all 17 influence weights ($\mu=0.20,0.25,\ldots,1.00$; 85 inputs per row, Borda user scores with median-gap calibration, expressed scores equal to innate scores). Entries report per-input win/tie/loss counts and mean margin (pp) against each baseline group and against the maximum over all six baselines.}
\label{tab:nonetwork_summary}
\begin{tabular}{llcccc}\toprule
Setting & Method & vs.\ Exact myopic & vs.\ Greedy/Rand. & vs.\ RivalLast & vs.\ All baselines\\\midrule
$n=100$, Popular & CaggRIM & 85/0/0 (+4.83) & 85/0/0 (+5.80) & 85/0/0 (+5.41) & 85/0/0 (+3.62)\\
$n=100$, Popular & CaggRIM++ & 85/0/0 (+7.13) & 85/0/0 (+8.11) & 85/0/0 (+7.72) & 85/0/0 (+5.92)\\
$n=100$, Heterog. & CaggRIM & 50/3/32 (+0.34) & 74/0/11 (+1.27) & 81/1/3 (+2.31) & 50/3/32 (+0.29)\\
$n=100$, Heterog. & CaggRIM++ & 84/1/0 (+2.44) & 85/0/0 (+3.37) & 85/0/0 (+4.41) & 84/1/0 (+2.39)\\
$n=1000$, Popular & CaggRIM & 83/1/1 (+2.69) & 84/0/1 (+3.25) & 76/0/9 (+1.94) & 74/1/10 (+0.79)\\
$n=1000$, Popular & CaggRIM++ & 85/0/0 (+3.26) & 85/0/0 (+3.82) & 83/0/2 (+2.50) & 83/0/2 (+1.35)\\
$n=1000$, Heterog. & CaggRIM & 27/1/57 ($-$0.59) & 38/0/47 ($-$0.21) & 58/0/27 (+0.21) & 27/1/57 ($-$0.60)\\
$n=1000$, Heterog. & CaggRIM++ & 52/0/33 (+0.09) & 64/0/21 (+0.47) & 83/0/2 (+0.89) & 52/0/33 (+0.08)\\
\bottomrule\end{tabular}
\end{table}

%% file: figures/table-lp-summary.tex
\begin{table}[htb!]\centering\scriptsize\setlength{\tabcolsep}{1.1pt}
\caption{Effect of influencer scoring-rule curvature across strictly monotone $\ell_p$ rules ($\Delta=21$; most concave to most convex). \textit{Synthetic}: $75$ valid $(\alpha,\beta)$ configurations vs.\ best of Random, Independent-greedy, and Sequential-greedy (\AlgonameAgg++ equals \AlgonameAgg). \textit{Networks}: $510$ paired inputs across six graphs (Email, CollegeMsg, Deezer, Congress, LastFM Asia, WikiVote; $17$ values of $\mu$, five seeds) vs.\ per-input maximum over all baselines (six AggRI, four CardRI). Entries show win/tie/loss and mean margin (pp).}
\label{tab:lp_summary}
\begin{tabular}{@{}lcccccc@{}}\toprule
 & \multicolumn{2}{c}{Synthetic (vs.\ greedy)} & \multicolumn{2}{c}{Net.\ Popular (vs.\ all)} & \multicolumn{2}{c}{Net.\ Heterog.\ (vs.\ all)}\\
\cmidrule(lr){2-3}\cmidrule(lr){4-5}\cmidrule(lr){6-7}
Rule & CaggRIM & CardRIM & CaggRIM++ & CardRIM & CaggRIM++ & CardRIM\\\midrule
Concave $p{=}10$ & 17/58/0 (+11.33) & 0/75/0 (0.00) & 310/200/0 (+0.06) & 49/370/91 (0.00) & 504/4/2 (+0.11) & 35/420/55 (0.00)\\
Concave $p{=}5$ & 17/57/1 (+11.29) & 0/75/0 (0.00) & 344/166/0 (+0.22) & 117/284/109 (0.00) & 500/1/9 (+0.30) & 90/345/75 (+0.01)\\
Concave $p{=}2$ & 25/41/9 (+16.61) & 3/72/0 (+1.85) & 320/93/97 (+0.46) & 144/142/224 ($-$0.06) & 375/2/133 (+0.38) & 128/236/146 (+0.08)\\
\midrule
Borda & 44/9/22 (+29.58) & 15/60/0 (+12.67) & 341/23/146 (+0.68) & 201/54/255 (+0.08) & 352/0/158 (+0.29) & 188/83/239 (+0.26)\\
\midrule
Convex $p{=}2$ & 66/0/9 (+40.17) & 30/45/0 (+30.20) & 434/0/76 (+2.19) & 404/7/99 (+2.05) & 397/3/110 (+0.36) & 390/4/116 (+1.89)\\
Convex $p{=}5$ & 75/0/0 (+33.43) & 55/20/0 (+43.60) & 439/11/60 (+1.43) & 435/8/67 (+1.40) & 176/7/327 ($-$0.20) & 441/13/56 (+1.54)\\
Convex $p{=}10$ & 75/0/0 (+30.70) & 75/0/0 (+54.47) & 397/5/108 (+0.52) & 420/11/79 (+0.64) & 60/6/444 ($-$0.44) & 284/14/212 ($-$0.23)\\
\bottomrule\end{tabular}
\end{table}

%% file: Source/appalgogeneral.tex


\section{Missing Proofs from the Main Body}\label{app:missingproofs}


\oneinf*

\begin{proof}
We construct a complete $(m-1)\times (m-1)$ weighted bipartite graph $\mathcal G$. The vertex set of $\mathcal G$ consists of two parts $\bar{\C}$ and $S=\{s_2,s_3,\dots, s_{m}\}$. For any $c_i\in \bar{\C}$ and  $s_j\in S$ we let the weight of $(c_i,s_j)$ be $w_{ij}$ 
and defined as
the number of users $u$ who ranked $c_i$ above $\fav$ before influencers' intervention and after or in tie with $\fav$ after it. 
We assume that the influencer places $\fav$ at $\sigma^{\Rule}(1)$. Thus, 
\[
w_{ij}=\left|
\left\{
u\mid  M[u,i]>0 \text{ and } (\sigma^{\Rule}(1)-\sigma^{\Rule}(j))\cdot W_{vu}\geq  M[u,i] 
\right\}\right|~.\]


Having matrix $M$, this graph can be constructed in $\Theta\left(m^2n\right)$ steps. 

 It is not hard to see that a maximum matching in this graph corresponds to an optimal solution to Problem \ref{prob:agg}.
The weighted maximum matching problem in a bipartite graph with integer weights can be solved using the Hungarian algorithm in time $\Theta(m^3)$, or using a faster algorithm in time $O(m^{2.5}\log(n+1))$~\cite{Duan2012-ua}. 
Thus, we conclude the premise. 
\end{proof}



\thmcoalition*
\begin{proof}
Unassigned influencers contribute zero; each independent decision is evaluated with only the acting influencer's contribution present.

Put $\Delta=\sigma^{\Rule}(1)-\sigma^{\Rule}(m)>0$. Take a user-only identity block and unit influencer-to-user weights. Give every user baseline target score $1$ and shared-rival score $1+k\Delta$. For each $i\leq k$, give user $u_i$ a designated rival $c_i$ with score $1+\Delta$. All other rival/user pairs have score $0$.

A single first action cannot remove the shared rival. Improving a designated user requires the full target-minus-$c_i$ differential $\Delta$, hence a maximum target score and the unique bottom position for $c_i$. Exactly one designated rival can occupy that position. Every exact maximizing first action therefore has value $1$ and leaves the shared rival outside the bottom position. Its contribution against that rival is strictly less than $\Delta$. Each of the remaining $k-1$ actions contributes at most $\Delta$, so the shared rival remains strictly above the target for every user, regardless of later choices.

Users outside the designated set cannot improve while the shared rival remains above. Each designated user can gain at most one position, so both objectives are at most $k$. Independent initial-state maximizers all give the target a maximum score; they cannot worsen target ranks, and the first gain persists. For the stated sequential policy, an action putting the target first cannot worsen any current target rank because weights are nonnegative and the rule is nonincreasing. Therefore an exact global marginal maximizer does not reduce the objective, preserving the first gain in its respective objective.

If a nonshared rival's total injected score exceeded the baseline-plus-injected target score, that rival and the shared rival would be above the target for every user. Since initial target ranks are at most three, no user could improve. A positive cardinality value therefore rules out such a rival; only a designated user's own rival can additionally remain above the target. No user then worsens and both objective values equal the number of improved designated users. A positive aggregate value also implies a positive cardinality value. Thus either policy has both objective values between $1$ and $k$, even when maximizers repeat a designated rival.

The coordinated profile puts the target first and the shared rival last for every influencer. Their total differential is $k\Delta$, tying the shared rival with the target at every user. Under the strictly-greater rank definition this gives cardinality improvement $n$ and aggregate improvement at least $n$. Comparing this feasible value with the myopic upper bound $k$ proves the claim; neither equality of the myopic value to $k$ nor optimality of this particular coordinated profile is required.
\end{proof}

%% file: Source/calMtrxPsudo.tex
\begin{algorithm}[h]
   \caption{\CalMatrx}
   \label{alg:calmtrx}
\begin{algorithmic}
   \State {\bfseries Input:} 
   \State set of $m$ products $\C=\{c_1,c_2,\dots c_m\}$ where $ \fav=c_m$.
   \State set of  $n$ users $\U=\{u_1,u_2,\dots, u_n\}$ and $\bij_{u_i}$, for $u_i\in \U$.
   \State the influence matrix $W$.
   \State initialize $M$ be an $n\times (m-1)$ matrix with all entries equal to $0$.  
   \For{$i=1:n$}
   \State $u=u_i$
   \State $\bij1=0 $
   \State{\color{blue} // find $\bij^*_{u_i}(\fav)$}
   \For{$\kappa=1:n$}
   \State $\bij1=\bij1+W_{u_\kappa u} \bij_{u_\kappa}(\fav)$
   \EndFor 
  
    \For{$j=1:m-1$}
      \State {\color{blue}// find $\bij^*_{u_i}(c_j)$}
       \State $\bij2=0$
      \For{$\kappa=1:n$}
    \State $\bij2=\bij2+W_{u_\kappa u_i} \bij_{u_\kappa}(c_j)$
\EndFor
   \State $M[i,j]=\bij2-\bij1$
\EndFor

\EndFor
 \State  {\bfseries Return} $M$ 
\end{algorithmic}
\end{algorithm}


%% file: Source/appmatching.tex
\section{Greedy algorithms for maximum weight matching in hypergraphs}\label{sec:hypergraph:matching}

\subsection{Greedy algorithm for maximum submodular weight matching} The following results is originally from \cite{nemhauser1978analysis} and \citep{calinescu2011maximizing} cleaned up and  simplified their proofs for $p$-extendible families. Here we present it for matchings in $\ell$-hypergraphs   which constitute a $\ell$-extendible family. 
\begin{theorem}\cite{nemhauser1978analysis,calinescu2011maximizing}\label{thm:mathcing:submodular}
Assume a $\ell$-hypergraph $\mathcal G=(V,E)$ with a monotone, submodular function defined on  subsets of its hyperedges $f:2^{E}\rightarrow \mathbb{R}^+$, satisfying $f(\emptyset)=0$. 
A greedy algorithm that picks an edge with maximum marginal gain at each iteration and removed the hyperedges intersecting it until an empty set is obtained provides a matching $S\subseteq E$ that approximates the optimal solution as follows:
\[f(S)\geq (\frac{1}{\ell+1})\max_{M\in {\mathcal I}}f(M)~,\]

    where $\mathcal I$ is the set of all the matchings in $\mathcal G$.
\end{theorem}
\begin{proof}
Assume that the greedy algorithm adds hyper-edges $e_1,e_2, \dots, e_k$ in this order. 
Let $S_0=\emptyset$ and $S_i=S_{i-1}\cup\{e_i\}$. Thus, the greedy algorithm outputs $S_k$. We define $\delta_i=f(S_i)-f(S_{i-1})$, note that $f(S_k)=\sum_{i=1}^k \delta_i$.

Let the optimal solution be $O$. We now partition  $O$ into sets of hyperedges $O_1,O_2,\dots , O_k$ defined as follows:
\begin{equation}\label{eq:paritionofedges} 
    O_i=\{e\in O\mid i=\min\{t: e\cap e_t\neq \emptyset\}\}~.
\end{equation}

In other words, we charge each optimal edge to the first greedy edge that removes it. 

 Note that for all $i$, $|O_i|\leq \ell$. Moreover, at iteration $i$, the edges at $O_{i}$ are still available.  By the selection of greedy choice we have that 
for any $i=1,\dots, k$, $f(S_{i-1}\cup \{e_i\})-f(S_{i-1})\geq f(S_{i-1}\cup \{e\})-f(S_{i-1})$ for any $e\in O_i$. Putting together:

\begin{equation}\label{eq:submo}
   \sum_{e\in O_i}[f(S_{i-1}\cup \{e\})-f(S_{i-1})]\leq \sum_{e\in O_i}[f(S_{i-1}\cup \{e_i\})-f(S_{i-1})]\leq |O_i|\delta_i\leq \ell \delta_i~. 
\end{equation}

Denoting the  the marginal gain of $f$, as: $f(A\mid B)=f(A\cup B)-f(B)$, we can use \cref{eq:submo} and using sub-modularity of $f$ write: 
\[
(1/\ell)f(O_i\mid S_{i-1})\leq (1/\ell )\sum_{e\in O_i}f(\{e\}\mid S_{i-1})\leq \delta_i~.
\]
 Since $S_{i-1}\subseteq S_k$ again, using sub-modularity of $f$ we have: 
$\delta_i\geq (\frac{1}{\ell})f(O_{i}\mid S_{k})$. 
Finally, because the sets $O_i$ partition $O$, submodularity
implies
\[
f(O\mid S_k)\leq \sum_{i=1}^k f(O_i\mid S_k).
\]

Putting together we obtain, 
\begin{align*}
    f(S_k)&=\sum_{i=1}^k \delta_i
    \geq (1/\ell )\sum_{i=1}^k f(O_i\mid S_k)
      \geq (1/\ell ) f(O\mid S_k)\\
    &\geq (1/\ell )\left(f(O)-f(S_k)\right)~.
\end{align*}

Thus, $(\ell+1)f(S_k)\geq f(O)$ which is the premise. 
\end{proof}

\subsection{Greedy algorithm for maximum (additive) weight matching}

\begin{theorem}\label{thm:mathcing:additive}
Assume a $\ell$-hypergraph $\mathcal G=(V,E)$ with a weight $w_e\in \mathbb{R}^+$ associated to each hyperedge $e\in E$.
For any $S\subseteq E$, we define $w(S)=\sum_{e\in S}w(e)$. 
A greedy algorithm that picks an edge with maximum weight  at each iteration and removes the edges intersecting it until an empty set is obtained provides a matching $S\subseteq E$ that approximates the optimal solution as follows:
\[w(S)\geq (\frac{1}{\ell})\max_{M\in {\mathcal I}}w(M)~,\]

    where $\mathcal I$ is the set of all the matchings in $\mathcal G$.
\end{theorem}
\begin{proof}

Assume that the greedy algorithm adds hyper-edges $e_1,e_2, \dots, e_k$ in this order. 
Let $S_0=\emptyset$ and $S_i=S_{i-1}\cup\{e_i\}$. Thus, the greedy algorithm outputs $S_k$. Note that $w(S_k)=\sum_{i=1}^k w(e_i)$.

Let the optimal solution be $O$. We partition $O$ to $O_1,O_2,\dots O_k$ using \cref{eq:paritionofedges}

Note that $|O_i|\leq \ell$ for all $i$ and that all edges in $O_i$ are available at round $i$. Thus, 
for any $e_i$, $w(e_i)\geq w(e)$ for any $e\in O_i$. Therefore, 

\[\ell \cdot  w(e_i)\geq \sum_{e\in O_i}w(e)= w(O_i)~.
\]
Therefore, $ w(S_k)=\sum_{i=1}^k w(e_i)
    \geq (1/\ell) \sum_{i=1}^k w(O_i)
    \geq (1/\ell )w(O)$~, which is the premise. 
\end{proof}